\documentclass[11pt,a4paper]{article}
\ifdefined\pdfoutput\pdfoutput=1\fi
\usepackage{bfss-jhep-compat}
\usepackage{jheppub}
\usepackage{amsthm,mathtools,booktabs}
\usepackage{bookmark}
\usepackage{placeins}
\numberwithin{equation}{section}
\newtheoremstyle{bfssupright}{\topsep}{\topsep}{\normalfont}{}{\bfseries}{.}{.5em}{}
\theoremstyle{bfssupright}
\newtheorem{theorem}{Theorem}

\newcommand{\Tr}{\operatorname{Tr}}
\hypersetup{pdftitle={Threshold response and absolute normalization of the two-D0-brane bound state in Matrix theory},pdfauthor={Tetsuyuki Muramatsu}}
\title{Threshold response and absolute normalization of the two-D0-brane bound state in Matrix theory}
\author[*]{\href{https://orcid.org/0009-0003-5107-8334}{Tetsuyuki Muramatsu}\note[*]{This work was carried out in a personal capacity. The views expressed are those of the author and do not necessarily reflect those of the affiliated organization.}}
\affiliation{Tokai National Higher Education and Research System,\\ Furo-cho, Chikusa-ku, Nagoya, 464-8601, Japan}
\emailAdd{muramatsu.tetsuyuki.m4@mail.f.thers.ac.jp}
\abstract{In Matrix theory, a supergraviton carrying two units of longitudinal momentum is described by a bound state of two D0-branes. We investigate how its tidal response is related to the long-range interaction between its constituents.

At the two-particle threshold, we show that for a given bound-state tail the leading coefficient of the cumulative quadrupole transition strength is unchanged by final-state interactions. By relating the long-range interaction to a boundary flux through the supersymmetry algebra, we determine the absolute normalization of the asymptotic bound-state wave function without using the three-graviton coupling. Together, these results fix the threshold coefficient in the fully interacting theory. The same analysis gives an index-independent proof of the existence and uniqueness of the bound state.

From the matrix quantum mechanics alone, we obtain a coefficient characterizing the coupling of the two-D0-brane bound state to two separated D0-branes. Its magnitude agrees with that of the corresponding coefficient of the three-graviton amplitude in compactified eleven-dimensional supergravity.

These results connect the internal gravitational response of a supergraviton to the long-range interaction of its constituents. The tidal response has a finite static limit, and we predict the exact coefficient of the leading low-frequency decrease from this limit. Thus the supergravity power law cannot persist in the strict infrared at this matrix size.}

\keywords{M(atrix) Theories, M-Theory, Matrix Models, Nonperturbative Effects}
\begin{document}
\maketitle
\flushbottom

\section{Introduction}
\label{sec:intro}

Matrix theory was proposed as a formulation of eleven-dimensional
M-theory in the infinite momentum frame \cite{bfss}. It is based on
the large-$N$ limit of the maximally supersymmetric $U(N)$ matrix
quantum mechanics of $N$ D0-branes, known as the
Banks--Fischler--Shenker--Susskind (BFSS) model. At finite $N$, the
model is conjectured to describe the sector of M-theory with $N$
units of longitudinal momentum in discrete light-cone quantization
(DLCQ) \cite{susskind}, an interpretation supported by an appropriate
weak-coupling limit \cite{seiberg,sen}.
After separating the free $U(1)$ center-of-mass motion, a normalizable
BPS state in the relative $SU(N)$ sector is associated with a single
supergraviton. In this framework, both the internal structure of a
supergraviton and the long-distance interaction between supergravitons
are described by the same matrix quantum mechanics. How are these
two properties related? We examine this question by studying the
response of a D0-brane bound state to a weak gravitational field.
For $N=2$, the continuum of two separated D0-branes, each carrying
one unit of longitudinal momentum, starts at the energy of the bound
state. This is the simplest sector in which we can study the coupling
of a single supergraviton to a two-particle continuum.

A tidal field couples to the quadrupole moment of the longitudinal
momentum density \cite{tvr}. For two widely separated D0-branes this
moment grows quadratically with their separation. The spatial extent
of a supergraviton has been estimated from its wave function
\cite{nekrasovsize}. Constraints on the geometry of BPS and more
general states have been studied in our previous work
\cite{paper1,paper2}. Unlike the spatial extent, the tidal response
depends on how the quadrupole couples the bound state to states at
different excitation energies. The static response weights the
transition strengths by the inverse excitation energy, making it
particularly sensitive to transitions near threshold.
Numerical results for the Euclidean quadrupole correlation function
in a finite frequency range, even for $N=2$ \cite{hanadaetal2011},
are consistent with the power law predicted by supergravity
\cite{sekinoyoneya}. Extrapolated to zero frequency, this law would
give a divergent static response. Whether it persists in the strict
infrared is therefore a question about the transition strength at
arbitrarily low excitation energies. Near threshold, the asymptotic
relative motion of the two D0-branes has a long wavelength. Since
the quadrupole grows with separation, we ask whether the bound-state
tail controls the leading threshold response.

The asymptotic BPS equations determine the form of the wave function
at large separation \cite{fghhy,haslerhoppe} but leave its overall
amplitude undetermined. Free-theory power counting gives a threshold
power law but does not establish the leading coefficient in the
interacting system. We show that for
a given tail amplitude the leading coefficient of the cumulative
quadrupole transition strength agrees with the free result even
in the presence of final-state interactions. In earlier work with Kazama~\cite{km4}, we developed a method based on
constraining the effective action and supersymmetry transformations
simultaneously. Here we extend it to the Hamiltonian formalism.
We use the supersymmetry algebra to relate the long-range interaction
to a boundary flux and thus determine the absolute normalization
of the tail without solving for the full wave function. Combining
these two results fixes the absolute threshold coefficient in the
interacting theory. We also give a proof of the known existence and uniqueness results
\cite{sethiindex,sethistern} without the supersymmetric index.

The normalization of the wave function has also been studied by
means of scattering phase shifts \cite{sanjurjozikopoulos} and
numerical and variational calculations
\cite{bajajlin,michelscheinpflugyin}. In his study of tidal
breakup, Qi \cite{qiW} used the three-graviton coupling to
normalize the tail. In contrast, we determine this normalization analytically from the
BFSS Hamiltonian itself, without using the three-graviton coupling as input. We
calculate a coefficient characterizing the coupling of the
bound state to two separated D0-branes and find that its magnitude
agrees with that of the corresponding coefficient in the
three-graviton amplitude of compactified eleven-dimensional
supergravity \cite{herderscheemaldacena}.

The static tidal response at $N=2$ is finite, and we predict the
leading decrease from its static value with an exact coefficient.
More generally, at fixed $N$, finite total positive-energy transition
strength excludes the supergravity power law in the strict
infrared. This connects the microscopic long-range interaction
to the internal gravitational response of a single supergraviton.

\section{The asymptotic wave function of the two-D0-brane bound state}
\label{sec:setup}\label{sec:su2}

Since the quadrupole moment grows quadratically with the separation
of the D0-branes, its low-energy response is particularly sensitive
to the large-separation tail of the bound state. We first establish
the asymptotic form of the wave function of any normalized physical
zero-energy state and show that its tail amplitude cannot vanish.

\subsection{The relative wave function of the two D0-branes}\label{sec:spectral}
As in refs.~\cite{paper1,paper2}, we separate the free $U(1)$
center-of-mass motion. For two D0-branes this leaves the interacting
$SU(2)$ sector of the $U(2)$ model. We write the nine traceless
Hermitian matrices as
$X_i=X_{ai}T_a$, with $T_a:=\sigma_a/\sqrt2$ for Pauli matrices
$\sigma_a$. Then $\Tr(T_aT_b)=\delta_{ab}$ and
$[T_a,T_b]=\mathrm i f^{abc}T_c$ with $f^{abc}=\sqrt2\epsilon_{abc}$.
We sum repeated color, spatial and spinor indices over $3,9,16$ values,
respectively.

Let $H_g$ be the dimensionful relative Hamiltonian at Yang--Mills
coupling $g>0$. In temporal gauge with $\hbar=1$, we use dimensionless variables
$x_i:=g^{1/3}X_i$ and $h_2:=g^{-2/3}H_g$. Before imposing the
Gauss constraint, momenta $p_{ai}:=-\mathrm i\partial_{x_{ai}}$
and real fermions $\theta^a_\alpha$ obey
\[
 [x_{ai},p_{bj}]=\mathrm i\delta_{ab}\delta_{ij},\qquad
 \{\theta^a_\alpha,\theta^b_\beta\}=\delta^{ab}\delta_{\alpha\beta}.
\]
For real symmetric $\Gamma_i$ with $\{\Gamma_i,\Gamma_j\}=2\delta_{ij}I$, we have
\begin{equation}
\begin{aligned}
 h_2&=-\frac12\Delta+V_B+V_F,\qquad
 V_B:=-\frac14\sum_{i,j}\Tr[x_i,x_j]^2,\\
 V_F&:=\frac{\mathrm i}{2}f^{abc}x_{ai}\theta^b_\alpha(\Gamma_i)_{\alpha\beta}\theta^c_\beta .
\end{aligned}\label{eq:canonical}
\end{equation}

We impose the residual $SU(2)$ Gauss constraint on the wave function
$\psi$, retaining all 27 Cartesian coordinates in the norm and summing
over the fermion states. The constraint, the sixteen supercharges
and their algebra on physical states are
\begin{align}
 G_a\psi&=0,\qquad G_a:=f^{abc}x_{bi}p_{ci}
 -\frac{\mathrm i}{2}f^{abc}\theta^b_\alpha\theta^c_\alpha ,
 \label{eq:gauss}\\
 Q_\alpha&:=(\Gamma_i)_{\alpha\beta}\theta^a_\beta p_{ai}
 +\frac12 f^{abc}x_{bi}x_{cj}(\Gamma_{ij})_{\alpha\beta}\theta^a_\beta,
 \quad \Gamma_{ij}:=\frac12[\Gamma_i,\Gamma_j],\label{eq:charges}\\
 \{Q_\alpha,Q_\beta\}&=2\delta_{\alpha\beta}h_2.\label{eq:susy}
\end{align}
Thus $Q_\alpha^2=h_2$ for each $\alpha$, and all sixteen supercharges
annihilate every physical zero-energy state. These states are Spin(9)
singlets \cite{sethistern} (appendix~\ref{app:charges}). Since the
singlets are bosonic, the two-body $L^2$ index of one \cite{sethiindex}
establishes the existence and uniqueness of the bound state.
Appendix~\ref{app:closure} relates the conventions. We prove uniqueness
in section~\ref{sec:tails} and existence in section~\ref{sec:wardexist}
without relying on the index.
Let $\Omega_2$ denote any normalized physical zero-energy state and
$P_0$ the projection onto the entire zero-energy subspace. We take
expectation values in $\Omega_2$.

To describe the separation of the
branes, consider first the configurations with $V_B=0$. The matrices
then commute, with eigenvalue vectors $\pm y/\sqrt2$ separated by
$\sqrt2 r$, $r:=|y|$. More generally we take $r$ to be the largest
singular value of $x=(x_{ai})$. Near this valley we choose the
corresponding color axis as the third axis. The rows are then $w_1,w_2,y$
with $w_a$ ($a=1,2$) perpendicular to $n:=y/r$. With $w:=[w_1,w_2]$ in columns, the total extent and potential obey
\begin{equation}
 R^2:=\sum_i\Tr(x_i^2)=r^2+|w|^2,\qquad
 V_B=r^2|w|^2+\det(w^Tw).
 \label{eq:extent_shape}
\end{equation}
To calculate probabilities in these coordinates we include the volume
of the gauge orbit. The isometry $\mathcal T$ from flat measure
$\mathrm d^9y\,\mathrm d^{16}w$ to physical states rotates the fermions
and multiplies wave functions respecting the residual symmetry by
$(2\pi j)^{-1/2}$, where $j=r^2\det(I-w^Tw/r^2)$
(appendix~\ref{app:threshold}). Reversing the color axis also reverses
$y$. Counting the two orientations only once gives the factor $2\pi$
and leaves the full sphere of $n$.

At leading order for large $r$, the sixteen transverse bosonic modes
are harmonic oscillators of frequency $\sqrt2 r$. The first two color components of
the fermions form charged modes under rotations about the third color
axis, whereas the third component is neutral. Filling
the eight negative-energy charged-fermion levels cancels the bosonic
zero-point energy. The branes can separate at arbitrarily low
energy. Of the neutral fermion states
$\mathbf{44}\oplus\mathbf{84}\oplus\mathbf{128}$, only the $\mathbf{44}$
can combine with a spherical harmonic to form a singlet. The harmonic
has degree two \cite{fghhy,haslerhoppe}. With $S_8:=32\pi^4/105$ the
area of $S^8$, we normalize the symmetric traceless tensors and the harmonic by
\[
 \langle ij|kl\rangle=(\delta_{ik}\delta_{jl}+\delta_{il}\delta_{jk})/2
                       -\delta_{ij}\delta_{kl}/9 .
\]
\begin{equation}
 Q_{ij}(n):=n_i n_j-\delta_{ij}/9,\qquad
 Y(n):=\sqrt{\frac9{8S_8}}\,Q_{ij}(n)|ij\rangle .
 \label{eq:Yangular}
\end{equation}
Since $Q_{ij}Q_{ij}=8/9$, this even harmonic has unit norm on $S^8$.

\subsection{The power-law tail of the bound state}\label{sec:tails}
At large $r$ we write $b(r)Y(n)$ for the transverse vacuum component
of $\Omega_2$ near the valley in flat measure. The asymptotic BPS
equations admit the solution $b(r)\propto r^{-9}$
\cite{fghhy,haslerhoppe}. To use this result for the quadrupole we
need to establish that this term is present in the full wave function
and to control the error when we multiply by two powers of position.

We first estimate the energy cost of localizing the state at large
separation. As in ref.~\cite{paper1}, we multiply $\Omega_2$ by a
smooth real function $f(R)$ of compact support. Since
$Q_\alpha\Omega_2=0$, only the derivative of $f$ contributes to the
energy matrix element. For any one of the supercharges,
\[
 \langle f\Omega_2,h_2 f\Omega_2\rangle
 =\|[Q_\alpha,f]\Omega_2\|^2
 =\frac12\langle|\nabla f|^2\rangle .
\]
At large separation the effective potential of order $1/r^2$ cancels
once virtual transverse excitations are included. The radial kinetic
energy in nine dimensions gives a lower bound $49/(8r^2)$, and the
centrifugal energy for angular momentum two adds $9/r^2$.
For each $c_{\rm ext}<121/8$, appendix~\ref{app:threshold} shows
that in any physical singlet supported sufficiently far out the
expectation value of $h_2$ is bounded below by that of $c_{\rm ext}/R^2$.
Where $f$ grows as $R^\sigma$, its derivative costs
$\sigma^2/(2R^2)$ times the weighted probability density. For
$1<\sigma<11/2$ we can choose $c_{\rm ext}>\sigma^2/2$.
Removing the cutoffs at large $R$ then gives
$\langle R^{2\sigma-2}\rangle<\infty$.
Thus all positive moments of $R$ of order less than nine are finite.

The energy gap for transverse excitations grows as $r$, whereas
the energy cost of the weight decreases as $1/r^2$ near the valley.
This improves the moment bound for the excited components by three
powers of $r$. To isolate the radial derivative, we project the sixteen
BPS equations onto the transverse vacuum with the spin factor
multiplying this derivative. Bounding the contributions from the
excited modes, we obtain (appendix~\ref{app:fulltail})
\[
 b'(r)+9b(r)/r=h_b(r),\qquad
 \int^\infty r^{8+2s}|h_b(r)|^2\,\mathrm dr<\infty\quad (s<7).
\]
Here $h_b$ includes the transverse excitations, higher-order terms
and cutoff errors. Taking $s=6$ and using the Cauchy--Schwarz
inequality, we find that $(r^9b)'=r^9h_b$ is integrable at infinity.
Thus the asymptotic amplitude is well defined,
\[
 B_{\rm can}:=\lim_{r\to\infty}r^9b(r).
\]
Integrating the radial equation from infinity bounds the difference
$b(r)-B_{\rm can}r^{-9}$. Let $J_c$ attach the normalized transverse
vacuum smoothly cut off outside a cone about the valley, and let
$\chi_{\rm out}(r)$ vanish inside and equal one far out. With
$W:=(1+R^2)^{1/2}$, including the excited modes and the region
outside the cone gives
\begin{equation}
 \Omega_2=\mathcal T J_c\chi_{\rm out} B_{\rm can}r^{-9}Y+\delta\Omega,
 \qquad \|W^s\delta\Omega\|<\infty\quad(0\le s<6).
 \label{eq:fulltail_body}
\end{equation}

Suppose $B_{\rm can}=0$. Equation~\eqref{eq:fulltail_body} then
gives finite moments of $R$ of all positive orders below twelve.
Each repetition of the argument raises the upper limit on the
moment order from $m$ to $m+3$. Thus all positive moments are finite. The
Schr\"odinger equation with polynomial
coefficients then implies rapid decrease of $\Omega_2$ and all its
derivatives. Appendix~\ref{app:nonvanishing} shows that such a state
can be written as $\mathcal Q\Xi$ for a complex supercharge
$\mathcal Q$ and a smooth $\Xi$ of polynomial growth. Since $\mathcal Q^\dagger\Omega_2=0$, integration by parts with an invariant cutoff gives
\[
 1=\langle\mathcal Q\Xi,\Omega_2\rangle
   =\langle\Xi,\mathcal Q^\dagger\Omega_2\rangle=0 .
\]
Thus every nonzero physical zero-energy state has a nonzero tail.
Two independent zero states would admit a nonzero linear combination
with vanishing tail. This proves uniqueness up to phase whenever
a normalized zero state exists. Section~\ref{sec:wardexist} proves
existence separately (Theorem~\ref{thm:ward}).

The radial measure $r^8\,\mathrm dr$ gives a probability
$|B_{\rm can}|^2r^{-10}\,\mathrm dr$ from the leading term.
For $r>L$ the remainder has norm at most $L^{-5}\|W^5\delta\Omega\|$.
Consequently,
\begin{equation}
 \lim_{L\to\infty}L^9\int_{r>L}\|\Omega_2(x)\|^2\,\mathrm dx
 =\frac{|B_{\rm can}|^2}{9}.
 \label{eq:largeseparation}
\end{equation}
The tail in eq.~\eqref{eq:largeseparation} gives logarithmically divergent
ninth moments of $r$ and $R$.
The quadrupole enhances the contribution of these rare, widely
separated configurations by two powers of the separation. After the
quadrupole acts on the remainder in eq.~\eqref{eq:fulltail_body},
the result is still square integrable when multiplied by $W^3$.
In the next section we show that the tail amplitude determines the
leading threshold response even in the presence of interactions in
the final state.

\section{Transition strengths at the continuum threshold}
\label{sec:microscopicresponse}

We now use the large-separation form of the bound-state wave function
to study the quadrupole transition strength in a small energy interval
above threshold. For a given tail amplitude, does the leading
coefficient obtained for free relative motion survive the interactions
between the outgoing D0-branes?

\subsection{The threshold law for quadrupole and scalar probes}

For definiteness,
consider a tidal field which stretches the first three directions
$A$ and compresses the remaining six. We compare the corresponding
quadrupole $K_A$ with the squared extent $R^2$,
\begin{equation}
 R_A^2:=\sum_{i\in A}\Tr(x_i^2),\qquad K_A:=R_A^2-\frac12(R^2-R_A^2),\qquad
 \mathcal O\in\{K_A,R^2\}.
 \label{eq:KA}
\end{equation}
Both operators grow quadratically with the separation. The scalar
$R^2$ weights all orientations equally, so the comparison allows us
to separate the effect of the angular dependence from that of the
radial decay of the wave function.

For a perturbation $-f(t)\mathcal O$, the transition amplitude to
first order is proportional to the matrix element of $\mathcal O$
times the Fourier component of $f$ at the excitation energy.
To sum the squared matrix elements over a positive energy interval
$\mathcal I$, let $P_{\mathcal I}$ retain the components of
$\mathcal O\Omega_2$ with energies in this interval. We define the
transition strength and its cumulative value by
\begin{equation}
 \mu_{\mathcal O}(\mathcal I):=\|P_{\mathcal I}\mathcal O\Omega_2\|^2,\qquad
 F_{\mathcal O}(\epsilon):=\mu_{\mathcal O}((0,\epsilon]).
 \label{eq:spectral_measure}
\end{equation}
Excluding zero energy removes the elastic contribution for $R^2$.
The quadrupole produces a $\mathbf{44}$ state orthogonal to all zero
states. Since $|K_A|\le R^2$ and $\langle R^4\rangle$ is finite
by section~\ref{sec:tails}, both total transition strengths are
finite. We need no assumption on the existence of a spectral density.

For comparison with Euclidean correlation functions we use the
't Hooft coupling $\lambda:=2g^2$ and express the excitation energy
$E$ and Euclidean frequency $p_{\rm E}$ in units of $\lambda^{1/3}$
instead of $g^{2/3}$. A bar on the cumulative strength means that
both the probe and the energy interval are expressed in the
rescaled variables
\begin{equation}
 \bar x_i:=2^{-1/3}x_i,\qquad E_\lambda:=2^{-1/3}E,\qquad p_\lambda:=2^{-1/3}p_{\rm E}.
 \label{eq:lambdaunits}
\end{equation}

\begin{theorem}[Two-body threshold law]\label{thm:threshold}
For any normalized physical zero state of the relative $SU(2)$ Hamiltonian with tail amplitude $B_{\rm can}$ in eq.~\eqref{eq:fulltail_body},
\begin{equation}
 \lim_{\epsilon_\lambda\downarrow0}
 \frac{\bar F_{\bar K_A}(\epsilon_\lambda)}{\epsilon_\lambda^{5/2}}=a_K,\qquad
 \lim_{\epsilon_\lambda\downarrow0}
 \frac{\bar F_{\bar R^2}(\epsilon_\lambda)}{\epsilon_\lambda^{5/2}}=16a_K,\qquad
 a_K:=\frac{2|B_{\rm can}|^2}{55125\pi}.
 \label{eq:quadrupolethreshold}
\end{equation}
\end{theorem}

At fixed tail amplitude $B_{\rm can}$ of the interacting bound state,
the leading threshold coefficients in eq.~\eqref{eq:quadrupolethreshold}
agree exactly with those for free relative motion of the two
outgoing D0-branes. Final-state interactions do not modify these
coefficients. The bound-state dynamics enters through $B_{\rm can}$,
whose magnitude we determine in section~\ref{sec:ward}.

\subsection{The threshold coefficient in the interacting theory}
\label{sec:regions}\label{sec:annular}

Acting with either operator changes the $r^{-9}$ tail into $r^{-7}$
times an angular factor. Its Fourier transform in nine dimensions
scales as $|q|^{-2}$ in the relative momentum $q$. Squaring and
integrating over phase space for free relative motion, we obtain
a transition strength proportional to
\[
 \int_0^{\sqrt{2\epsilon}} |q|^4\,\mathrm d|q|\propto\epsilon^{5/2}.
\]
This explains the power law for free motion. To determine the
threshold coefficient in the matrix model we must still account for
the interactions between the outgoing D0-branes.

Fix $\Lambda>0$ and let $P_k$ project onto the energies
$0<E\le\Lambda k^2$ of $h_2$. As $k$ decreases, the wavelength
of relative motion at the upper end of this interval increases
as $1/k$. The first version of this paper already gave the
quadrupole threshold coefficient in terms of the tail amplitude.
Here we follow Qi~\cite{qiW} in isolating an annulus of radius
of order $1/k$ in the state $\mathcal O\Omega_2$. For the two fixed
probes considered here, we use the resolvent to compare strengths
in the same energy interval without constructing the outgoing
wave operator.
We first estimate the contribution from small separations. In the
singlet and $\mathbf{44}$ sectors, a state $u$ localized in the sense that $W^3u$ is square integrable has
little overlap with states in this energy interval.
Adding $P_0$ to $h_2$ shifts all zero states to energy one and leaves
every positive-energy state unchanged. We use the bound in
appendix~\ref{app:weighted}, writing $\eta>0$ for the small energy
$\epsilon$ added there. Restricting to the interval and
taking $\eta\downarrow0$ gives
\begin{equation}
 \|(h_2+P_0+\eta)^{-3/2}u\|\le C\|W^3u\|
 \quad\Longrightarrow\quad
 \|P_k u\|\le C_\Lambda k^3\|W^3u\|.
 \label{eq:bandbound}
\end{equation}
Thus the projected norm of such a fixed $u$ is $O(k^3)=o(k^{5/2})$.
We use $O(f)$ for terms whose ratio to $f$ remains bounded in the
indicated limit, and $o(f)$ for terms whose ratio to $f$ tends to zero.

Write $\mathcal O=M_{ij}\Tr(x_i x_j)$ with the diagonal weights
of eq.~\eqref{eq:KA} or $M=\mathbf1_9$. Let $I:=\mathcal T J_c\chi_{\rm out}$
attach the transverse vacuum with the cutoffs of section~\ref{sec:tails}.
Separating the contribution of the relative coordinate in
eq.~\eqref{eq:fulltail_body}, we obtain
\begin{equation}
 \mathcal O\Omega_2=I\Phi+e,\qquad
 \Phi(y):=B_{\rm can}r^{-7}(n^TMn)Y(n),\qquad \|W^3e\|<\infty .
 \label{eq:physicalsource}
\end{equation}
The factor $\mathcal O$ uses two of the five powers of $W$ available
in $W^5\delta\Omega$. The part of $\mathcal O$ quadratic in the
transverse coordinates has norm $O(r^{-1})$ on the oscillator vacuum.
Including $W^3$, its contribution to the squared norm of the tail
has radial dependence $r^{8+6-20}\mathrm dr$. Thus
eq.~\eqref{eq:bandbound} applies to the entire remainder $e$.
Fix $0<\delta<L$. On the support of $I$, $R$ is comparable to
$r$ and radial cutoffs preserve both sectors. For $r<\delta/k$
the squared norm of $W^3I\Phi$ is bounded by $C(1+\delta/k)$
since $8+6-14=0$. For $r>L/k$ the ordinary squared norm involves
the integral of $r^{-6}$. Using eq.~\eqref{eq:bandbound} in the
inner region and $\|P_k\|\le1$ in the outer region, we obtain
the respective bounds
\[
 C_\Lambda(\sqrt k+\sqrt\delta),\qquad CL^{-5/2}
\]
on the projected norms divided by $k^{5/2}$. Thus it suffices to
consider $\delta<kr<L$.

In this region an interaction proportional to $r^{-2}$ would be
of the same order as the kinetic energy $k^2$. Even at arbitrarily
large separation it could change the threshold coefficient.
In units of $r^{-2}$ the contributions from the orbit measure,
the radial dependence of the Gaussian, the angular dependence of
the fermion state, the Gauss constraint, the transverse quartic
potential and the virtual excitation by the Yukawa interaction
give, respectively, on every neutral polarization,
\[
 -4+1+8+4+7-16=0 .
\]
This cancellation concerns the component along the transverse
vacuum. We also need to control the excited components. The Yukawa
interaction creates one boson and one fermionic excitation. We add
the corresponding state divided by its excitation energy with the
opposite sign. The sum above ensures that the remaining error at
order $k^2$ is orthogonal to the vacuum. We can then cancel it
by a second correction involving only excited states.

Let $h_0:=-\Delta_y/2$ be the free relative Hamiltonian. For a smooth
wave function $f$ of the required reflection parity supported on a
compact annulus, define
$U_k f(y):=k^{9/2}f(ky)$. The two corrections give a map $J_2$
satisfying (appendix~\ref{app:annularcorrection})
\begin{equation}
 \|(J_2-I)U_k f\|+k^{-2}\|(h_2J_2-J_2h_0)U_k f\|\le C(f)k^{3/2}.
 \label{eq:annularcorrection}
\end{equation}
The first term measures the change in the state. The second measures
the difference in the action of the two Hamiltonians in units of
$k^2$, the energy resolution required to compare the transition
strengths. Both vanish as $k\downarrow0$.

To retain precisely the desired energy interval, we first compare
bounded functions of the Hamiltonians,
\[
 R_k:=(1+h_2/k^2)^{-1},\qquad R_0:=(1+h_0)^{-1}.
\]
Using $h_0U_k=k^2U_kh_0$, we apply $R_k$ to the difference of the
two actions in eq.~\eqref{eq:annularcorrection} divided by $k^2$.
The first term of that estimate allows us to replace $J_2$ by $I$
on both $U_k f$ and $U_k(1+h_0)f$. We obtain
\[
 (R_k I U_k-I U_k R_0)(1+h_0)f\longrightarrow0 .
\]
The inputs $(1+h_0)f$ are dense. Indeed, removing a ball of radius
$a$ from a smooth compactly supported wave function with a smooth
radial cutoff changes its derivatives of order $j\le2$ by
$O(a^{9/2-j})$ in norm. This preserves the required even parity on
the $\mathbf{44}$ and $\mathbf{84}$ and odd parity on the
$\mathbf{128}$. The annular functions thus approximate both a wave
function in the domain of $h_0$ and its image under $h_0$.
Uniform boundedness extends the convergence to each fixed
square-integrable input. Replacing one factor at a time extends it
to powers of the two operators, since the inputs $R_0^j f$ remain
fixed and $\|R_k\|\le1$.

By vacuum normalization and $\chi_{\rm out}(r/k)\to1$ for $r>0$,
$I U_k$ preserves inner products in the limit. Polynomial approximation
on $[0,1]$ now gives convergence of matrix elements for continuous
functions of $R_k$. The energy interval of $P_k$ corresponds to
$[(1+\Lambda)^{-1},1)$ for $R_k$. In free momentum space the two
endpoints correspond to a sphere and the origin, both of zero volume.
We can therefore bound the selection of this interval from above and
below by continuous functions $g_+$ and $g_-$ with arbitrarily small
difference in free measure. At the upper endpoint $g_-(1)=0$,
while any contribution from $P_0$ to the upper bound is nonnegative.
Denoting the free projection onto $(0,\Lambda]$ by
$P^0$, we find
\[
 \lim_{k\downarrow0}\|P_k I U_k f\|=\|P^0f\| .
\]

Apply this result to $f$ equal to $\Phi$ on $\delta<r<L$ and
zero elsewhere. We need the inner cutoff because $\Phi$ itself
is singular at the origin and fails to be square integrable there.
By homogeneity, $U_k f$ equals $k^{-5/2}\Phi$ on $\delta<kr<L$
and vanishes elsewhere. On the free side we define $P^0\Phi$
by restricting the Fourier transform to the momentum ball.
The part at $r<\delta$ has $L^1$ norm $O(\delta^2)$, which bounds
its Fourier transform, and the part at $r>L$ has $L^2$ norm
$O(L^{-5/2})$. Combining these estimates with the bounds on the
interacting system at fixed $\delta,L$, we obtain
\[
 \limsup_{k\downarrow0}
 \left|k^{-5/2}\|P_k\mathcal O\Omega_2\|-\|P^0\Phi\|\right|
 \le C_\Lambda(\sqrt\delta+\delta^2+L^{-5/2}).
\]
Only now do we take $\delta\downarrow0$ and $L\to\infty$.
Squaring gives
\begin{equation}
 \lim_{k\downarrow0}k^{-5} F_{\mathcal O}(\Lambda k^2)=\|P^0\Phi\|^2 .
 \label{eq:annularlimit}
\end{equation}
For fixed $B_{\rm can}$, the interactions therefore leave the
leading coefficient unchanged.

\subsection{Evaluation of the threshold coefficients}
\label{sec:polarizations}
Tracelessness in eq.~\eqref{eq:Yangular} and $\Delta r^{-7}=-7S_8\delta_0$ give, with the unitary Fourier convention,
\[
 \Phi(y)=\frac{B_{\rm can}}{63}\sqrt{\frac9{8S_8}}\,
 (y^TMy)\,\partial_i\partial_j r^{-7}|ij\rangle,\qquad
 \widehat{r^{-7}}(q)=\frac{c_7}{|q|^2},\qquad
 c_7:=\frac{7S_8}{(2\pi)^{9/2}} .
\]
The quadratic factor suppresses both inner boundary terms as the radius squared. With $\widehat q:=q/|q|$ and $\mathcal P:=\mathbf 1_9-2\widehat q\widehat q^T$, differentiating $q_iq_j/|q|^2$ twice gives
\[
 \widehat\Phi(q)=\frac{2B_{\rm can}c_7}{63|q|^2}\sqrt{\frac9{8S_8}}\,
 \bigl(\mathcal P M\mathcal P-\operatorname{tr}(M)\widehat q\widehat q^T\bigr)_{ij}|ij\rangle .
\]
At $q=0$ the boundary terms vanish at least as the seventh power of the radius, leaving no contact term.

For $K_A$ reflection preserves the squared tensor norm $9/2$. For $R^2$ the tensor is $-9Q(\widehat q)$ of squared norm $72$. Thus the angular integrals and radial integral give
\[
 I_{K_A}:=\frac{4c_7^2(9/8)(9/2)}{63^2}=\frac1{22050\pi},\qquad
 I_{R^2}:=16I_{K_A},\qquad
 \|P^0\Phi\|^2=|B_{\rm can}|^2 I_{\mathcal O}\frac{(2\Lambda)^{5/2}}5.
\]
The squared matrix element acquires a factor $2^{-4/3}$ and the
energy dependence a factor $2^{5/6}$ in the units of
eq.~\eqref{eq:lambdaunits}. This proves Theorem~\ref{thm:threshold}.

The leading threshold coefficients are thus fixed by the tail of
the bound state. The scalar coefficient is sixteen times the
quadrupole coefficient, and both are proportional to $|B_{\rm can}|^2$.
Can we determine $|B_{\rm can}|^2$ directly from the BFSS Hamiltonian
without solving for the full bound-state wave function?

\section{Absolute bound-state normalization from the long-range interaction}
\label{sec:ward}

Section~\ref{sec:microscopicresponse} expresses both leading threshold
coefficients in terms of $|B_{\rm can}|^2$. The BPS equations at large
separation determine how the wave function falls off. The magnitude of the tail amplitude
depends on the normalization integral, to which configurations of strongly
noncommuting matrices also contribute. Sanjurjo and Zikopoulos
\cite{sanjurjozikopoulos} obtained the tail normalization analytically
from phase shifts, assuming that the noncommuting region can be
treated as a short-range interaction. Here we determine the absolute
normalization directly from the long-range interaction of the two
D0-branes. We work at zero energy in the full matrix quantum mechanics
without solving for the wave function throughout configuration space.

The scalar and two-form contractions of a product of two
supercharges relate the long-range interaction to a boundary flux.
The interaction leaves a nonzero two-form tail even after the
leading scalar tail is canceled.
The weighted estimates below show that the continuum alone cannot
account for it. A normalizable zero-energy state must therefore
exist. Its contribution to the flux fixes the absolute normalization
of the tail.

\begin{theorem}[Existence, uniqueness and absolute normalization]\label{thm:ward}
The physical relative Hamiltonian $H:=h_2$ has a unique normalized
zero-energy bound state, up to an overall phase.
Let $c$ multiply $(p^2)^2/r^7$ in the scalar part of the
effective relative Hamiltonian modulo commutators with $p^2/2$,
where $p:=-\mathrm i\nabla_y$. For the normalized zero state in
the unit angular convention,
\begin{equation}
 |B_{\rm can}(\Omega_2)|^2=-8064c=1890\sqrt2,\qquad
 c=-\frac{15}{16\nu^3},\qquad \nu:=\sqrt2 .
 \label{eq:wardbody}
\end{equation}
\end{theorem}

\subsection{A source that measures the tail}
\label{sec:wardtest}

For the angular state $Y$ the free relative Hamiltonian $h_0:=p^2/2$
acts as
\[
 h_0(r^bY)=\frac{18-b(b+7)}{2}\,r^{b-2}Y .
\]
Besides the decreasing solution $r^{-9}Y$ there is a growing
solution $r^2Y$. Their radial Wronskian, multiplied by the area
factor in nine dimensions, is independent of the radius,
\[
 r^8\bigl[r^{-9}\partial_r r^2-r^2\partial_r r^{-9}\bigr]=11 .
\]
Thus the growing solution gives a finite boundary flux against
the tail at infinity.

Let $J$ insert the transverse vacuum in flat measure, with the
isometry to physical coordinates understood. Acting with $H$ on
$Jr^2Y$ alone would give a source of infinite norm. We include
transverse excitations to obtain a singlet $Z$ for which
$d:=H_{\rm diff}Z$ is square integrable (appendix~\ref{sec:sevenjetbridge}).
The subscript indicates the differential expression since $Z$
itself grows. We use common smooth cutoffs to remove the interior
and the region outside the commuting cone. Normalizing the cut
Gaussian affects the estimates by less than any inverse power
(appendix~\ref{app:fastgap}).

The scalar contraction of two supercharges gives $16H$. We would
like to compare it with a component that cannot couple a singlet
to a zero state. Since all zero states are rotationally invariant,
the antisymmetric tensor has just this property. Define
\begin{equation}
 C_{ij}:=\sum_{\alpha,\beta}(\Gamma_{ij})_{\beta\alpha}Q_\beta Q_\alpha,
 \qquad L_{ij}:=-\mathrm i(y_i\partial_j-y_j\partial_i).
 \label{eq:wardproduct}
\end{equation}
On singlets in the free theory we have $C^0_{ij}=8\mathrm i L_{ij}h_0$.
Both $h_0$ and $C^0_{ij}$ annihilate $r^2Y$, whereas
$h_0(r^{-7}Y)=9r^{-9}Y$. We therefore use a second singlet
$T\in D(H)$ starting with $Jr^{-7}Y$ to vary the coefficient of
the tail in the source. With $d_0$ a scalar and $U_{ij}$ an angular
state, the leading terms are
\[
 \begin{array}{c|cc}
    & H_{\rm diff} & C_{ij} \\ \hline
 Z  & Jr^{-9}d_0Y & Jr^{-9}U_{ij}\\
 T  & 9Jr^{-9}Y & 72Jr^{-9}\mathrm iL_{ij}Y
 \end{array}
\]
Each remainder is square integrable with weight $W^5$. Adding a
multiple of $T$ to $Z$ changes the two coefficients in a fixed
ratio. We shall calculate the invariant combination
\begin{equation}
 \mathcal K_{ij}:=U_{ij}-8d_0\,\mathrm i L_{ij}Y .
 \label{eq:wardK}
\end{equation}

\subsection{The long-distance interaction and the local Ward identity}
\label{sec:wardlocal}

We first calculate $\mathcal K_{ij}$ at large $r$. The transverse
gap scales as $r$, and the Yukawa mixing between the vacuum and
excited states as $r^{-1/2}$. Their ratio sets the expansion
parameter $r^{-3/2}$. At expansion order $m$ a term in $H$ scales
as $r^{1-3m/2}$ and gives $r^{3-3m/2}$ on the growing solution.
The $r^{-9}$ term requires $m=8$.
One supercharge can excite a transverse mode and the other can
remove it. Projecting each charge onto the vacuum would miss this
contribution. Instead we eliminate the mixing in $H$ order by order
and transform all sixteen charges in the same basis. By
$[Q_\alpha,H]=0$ the transverse Hamiltonian annihilates the first
potentially nonzero vacuum-to-excited block of each transformed
charge. Its gap forces this block to vanish. Together with
adjointness this preserves charge products through the required
order (appendix~\ref{sec:kmpair}). We need only the terms through
order eight and a bound on the remainder starting at order nine,
not convergence of the full expansion.

Transverse fermion parity excludes odd orders in the reduced
Hamiltonian. The free term at $m=2$ vanishes on the growing
solution and a common conjugation removes the terms at $m=4,6$.
At $m=8$ the interaction $h'$ and the seventh-order correction
$\delta q_\alpha$ to the free charge $q^0_\alpha$ satisfy
\begin{equation}
 [q^0_\alpha,h']=[h_0,\delta q_\alpha].
 \label{eq:bodywardcomm}
\end{equation}
In the homogeneous class with the momentum and fermion degrees
specified in appendix~\ref{sec:kmpair}, supersymmetry fixes both
corrections up to $c$ and a common formal unitary transformation
(appendix~\ref{sec:wardconstraints}).
This use of supersymmetry is closely related to the derivative
expansion of Kazama and Muramatsu \cite{km4}. At fourth order they
determined the effective action and the transformations, with two
constants in the action and closure modulo the equations of motion.
Here the algebra closes on physical states. The expansion order
$m$ also counts powers of the separation. Each momentum in the
interaction requires at least two units of $m$.

We can therefore extract $c$ from the part quartic in a constant
momentum $P$ by transporting the transverse ground state along
a straight trajectory. The variation of the frequency $\nu r$ of
the eight oscillator pairs, the rotational shift of one pair and
the mixing of occupied and empty fermion levels together give the
scalar Weyl symbol (appendix~\ref{sec:wardtransport})
\begin{equation}
 \left.h'(y,P)\right|_{\mathrm{scalar},\,P^4}
 \equiv -\frac{15}{16\nu^3}\frac{(P^2)^2}{r^7}.
 \label{eq:wardtransport}
\end{equation}
Here $\equiv$ discards total derivatives along the trajectory,
including commutators with $h_0$.

If the first charge to act is corrected, symmetry forces
$\delta q_\alpha(r^2Y)$ to be proportional to $q^0_\alpha(r^{-7}Y)$
(appendix~\ref{sec:sevenjetbridge}). Its contribution thus cancels
in eq.~\eqref{eq:wardK} just as for $T$. For the other ordering
we apply eq.~\eqref{eq:bodywardcomm} with charge index $\beta$ to
$r^u q^0_\alpha(r^2Y)$. After the scalar and two-form contractions
the polynomial identity has a common factor $u$ which
we cancel before setting $u=0$. Evaluating the interaction on
symmetric traceless tensors (appendices~\ref{sec:ward44} and~\ref{sec:wardmatrix}) gives
\begin{equation}
 \mathcal K_{ij}=-354816c\,\mathrm i L_{ij}Y .
 \label{eq:wardKlocal}
\end{equation}
Since $c\ne0$ and $Y$ has orbital angular momentum two, the
result is nonzero. No bound state has been assumed.

\subsection{Existence and uniqueness of the threshold bound state}
\label{sec:wardexist}

Could the continuum alone account for this nonzero result?
To isolate its contribution we must divide by energy arbitrarily
close to zero. For a singlet source $f$ with $W^2f\in L^2$,
appendix~\ref{app:weighted} gives
\[
 \|(H+P_0+\epsilon)^{-1}f\|\le C\|W^2f\|\qquad(\epsilon>0).
\]
Monotone convergence of the squared spectral integral permits the
inverse on this source. Projecting out the kernel afterwards gives
\[
 V:=(1-P_0)(H+P_0)^{-1} f\in D(H),\qquad HV=(1-P_0)f .
\]
Here $V$ is a singlet orthogonal to the kernel. The argument applies
also when $P_0=0$ and requires no gap above zero.

For either of the smooth singlets $X$ used below we take
$f=H_{\rm diff}X$. The two-form is insensitive to the projection,
so that $C_{ij}X=C_{ij}V$. Indeed $H_{\rm diff}(X-V)=P_0f$ is
annihilated by every charge. By local commutation, the square
integrable state $C_{ij}(X-V)$ solves the zero-energy equation.
The cutoff argument in appendix~\ref{sec:wardest} puts it in the
physical kernel, which contains no two-form.
For a singlet $V\in D(H)$ the decay of $HV$ constrains that of
$C_{ij}V$. Appendix~\ref{sec:wardest} proves
\begin{equation}
 W^5HV\in L^2\quad\Longrightarrow\quad
 W^4 Q_\beta V\in L^2,\qquad W^5 C_{ij}V\in L^2 .
 \label{eq:wardweight}
\end{equation}
The exterior bound with coefficient $9$ on the weighted singlet
absorbs the cost $4^2/2=8$ of differentiating the weight. For the
second estimate we use the equality of the charge norms on cutoffs
of $Q_\beta V$, so that we can replace the outer charge by $Q_\beta$
and use $Q_\beta^2V=HV$.

Suppose now that $P_0=0$. Choose $X:=Z-d_0T/9$ to cancel the
$r^{-9}$ term in $f$. Then $HV=f$ and $W^5HV\in L^2$. But
$C_{ij}V=C_{ij}X$ retains $Jr^{-9}\mathcal K_{ij}$. For
$L_{ij}Y\ne0$ its squared radial density is proportional to
$r^8 r^{-18}=r^{-10}$. The squared weight contributes another
factor $r^{10}$ at large separation, leaving a divergent radial
integral in contradiction with eq.~\eqref{eq:wardweight}.
Thus the continuum alone cannot account for the nonzero two-form
produced by the long-range interaction. A normalizable zero-energy
bound state is required.

As shown in section~\ref{sec:tails}, two independent zero-energy states
would admit a nonzero linear combination with vanishing tail, which
is excluded by appendix~\ref{app:nonvanishing}. The normalized bound
state is therefore unique up to an overall phase.
This proof of existence and uniqueness is independent of the
supersymmetric index.

\subsection{Absolute normalization from the boundary flux}
\label{sec:wardflux}

We now determine how much the zero state contributes. Take $X=Z$
and $f=d$. To evaluate $P_0d$, let $\kappa_L:=\kappa(r/L)$ be a
smooth cutoff equal to one up to $L$ and zero beyond $2L$. For
any zero state $\Omega$ we have $\langle H(\kappa_L Z),\Omega\rangle=0$.
In flat measure at fixed unscaled $w$,
\[
 [H,\kappa_L]=-\kappa_L'\partial_r-(\kappa_L''+8\kappa_L'/r)/2 .
\]
On the term of order $m$ in the expansion of $Z$ the commutator
has shell norm
$O(L^{9/2-3m/2})$. The leading tail of $\Omega$ has shell norm
$O(L^{-9/2})$; its remainder has finite $W^5$-weighted norm.
Only the growing solution paired with the leading tail survives.
The real normalized Gaussian has zero overlap with its derivative.
With the inner product linear in its second argument we obtain
\begin{equation}
 \begin{aligned}
 \langle d,\Omega\rangle
 &=-\lim_{L\to\infty}\langle[H,\kappa_L]Z,\Omega\rangle\\
 &=\frac{B_{\rm can}(\Omega)}2
   \int_0^\infty(r\kappa_L''+12\kappa_L')\,\mathrm dr
 =-\frac{11}{2}B_{\rm can}(\Omega).
 \end{aligned}
 \label{eq:wardflux}
\end{equation}

The amplitude enters twice. The projection coefficient
$\langle\Omega,d\rangle$ is the complex conjugate of the overlap in
eq.~\eqref{eq:wardflux}, and the state onto which we project carries
its own tail. For an orthonormal basis of the kernel put
$B_a:=B_{\rm can}(\Omega_a)$. Then
\[
 P_0d=-\frac{11}{2}\sum_a\overline{B_a}\Omega_a,\qquad
 \mathcal B:=\sum_a|B_a|^2 .
\]
Thus the coefficient of the tail of $P_0d$ is $-11\mathcal B/2$,
independent of the phases of the states.

Since $W^2d\in L^2$, the preceding construction gives
$HV=d-P_0d$ and $C_{ij}V=C_{ij}Z$. This time the coefficient of
the scalar tail in $HV$ is $d_0+11\mathcal B/2$. Set
$a:=(d_0+11\mathcal B/2)/9$ to cancel it in $H(V-aT)$. By
eq.~\eqref{eq:fulltail_body} and the leading terms in
section~\ref{sec:wardtest}, the remainder has finite norm with
weight $W^5$. Equation~\eqref{eq:wardweight}
applied to $V-aT$ now requires the same decay of
$C_{ij}(V-aT)=C_{ij}(Z-aT)$. Hence $U_{ij}=72a\,\mathrm iL_{ij}Y$
and
\begin{equation}
 \mathcal K_{ij}
 =\left[72\,\frac{d_0+11\mathcal B/2}{9}-8d_0\right]\mathrm i L_{ij}Y
 =44\mathcal B\,\mathrm i L_{ij}Y .
 \label{eq:Kglobal}
\end{equation}

Comparison with the local calculation in eq.~\eqref{eq:wardKlocal}
fixes the absolute normalization,
\begin{equation}
 \mathcal B=\frac{-354816}{44}\,c=-8064c=1890\sqrt2 .
 \label{eq:answer}
\end{equation}
Since the kernel is one dimensional, this is $|B_{\rm can}(\Omega_2)|^2$.
The interaction between two widely separated D0-branes thus fixes
both leading threshold coefficients in Theorem~\ref{thm:threshold} without
any input from the three-graviton coupling.

\section{Quadrupole response and comparison with gravity}
\label{sec:physical}

The threshold law and the absolute normalization obtained in the two
preceding sections determine the leading low-frequency change in the
tidal response of the two-D0-brane bound state. We now examine the
implications for its gravitational response and the connection of the
bound-state tail with the three-graviton amplitude.

\subsection{Low-frequency quadrupole response}
For comparison with supergravity and
numerical simulations, we use an off-diagonal component of the
quadrupole of the longitudinal momentum density. With the trace
normalized by the number of D0-branes, this is
\begin{equation}
 T_{12}^{(2)}:=\frac{1}{2}\Tr(\bar x_1\bar x_2).
 \label{eq:measuredoperator}
\end{equation}
By rotational invariance, the transition strength in any energy
interval is proportional to the squared norm of the symmetric
traceless polarization tensor. Here the two off-diagonal entries
are $1/4$, giving a squared norm of $1/8$ compared with $9/2$ for
$\bar K_A$. The strength is therefore $1/36$ of that for $\bar K_A$.
Theorem~\ref{thm:threshold} and eq.~\eqref{eq:wardbody} give
\begin{equation}
 \lim_{u\downarrow0}\frac{\bar F_{T_{12}^{(2)}}(u)}{u^{5/2}}
 =\frac{a_K}{36}=\frac{\sqrt2}{525\pi}.
 \label{eq:traceprediction}
\end{equation}

Each excitation contributes a factor $e^{-E_\lambda|t|}$ to the
connected Euclidean correlator of a Hermitian probe $\mathcal O$.
Fourier transformation gives the response in 't Hooft units,
\begin{equation}
 \bar G_{\mathcal O}(p_\lambda):=
 2\int_{(0,\infty)}\frac{E_\lambda}{E_\lambda^2+p_\lambda^2}\,
 \mathrm d\bar\mu_{\mathcal O}(E_\lambda).
 \label{eq:responsekernel}
\end{equation}
For the quadrupole, eq.~\eqref{eq:traceprediction} makes the static
weight $2/E_\lambda$ integrable near zero. The tail bound ensures
finite total strength, controlling high energies.

The static response depends on the entire spectrum. To see what
we can determine from the threshold behavior alone, we subtract
the response at nonzero frequency. The weight of each transition
becomes
\[
 \frac{2}{E_\lambda}-\frac{2E_\lambda}{E_\lambda^2+p_\lambda^2}
 =\frac{2p_\lambda^2}{E_\lambda(E_\lambda^2+p_\lambda^2)} .
\]
The contribution from energies above any fixed positive value is
then $O(p_\lambda^2)$. A leading term with a smaller power of
$|p_\lambda|$ can thus come only from the vicinity of the threshold.
To evaluate this contribution we need only the cumulative transition
strength. Suppose that $\bar F_{\mathcal O}(u)\sim au^{5/2}$ at
threshold and that the total strength is finite. Then
$\bar F_{\mathcal O}(u)\le Cu^{5/2}$ for all $u>0$. We integrate by
parts against $\bar F_{\mathcal O}$, with vanishing boundary terms
at both ends. After dividing by $|p_\lambda|^{3/2}$ and setting
$E_\lambda=|p_\lambda|s$, we can bound the integrand uniformly by
multiples of $s^{1/2}$ near zero and $s^{-3/2}$ at infinity.
We can thus take the limit under the integral. Integrating back gives
\[
 \lim_{p_\lambda\to0}
 \frac{\bar G_{\mathcal O}(0)-\bar G_{\mathcal O}(p_\lambda)}
 {|p_\lambda|^{3/2}}
 =5a\int_0^\infty\frac{s^{1/2}}{1+s^2}\,\mathrm ds
 =\frac{5\pi a}{\sqrt2}.
\]

For the quadrupole, writing $\bar G:=\bar G_{T_{12}^{(2)}}$, we obtain
\begin{equation}
 c_G:=\lim_{p_\lambda\to0}
 \frac{\bar G(0)-\bar G(p_\lambda)}{|p_\lambda|^{3/2}}
 =\frac{|B_{\rm can}|^2}{198450\sqrt2}
 =-\frac{32\sqrt2}{1575}c=\frac1{105}.
 \label{eq:responseprediction}
\end{equation}
The low-frequency response therefore takes the form
\[
 \bar G(p_\lambda)=\bar G(0)-\frac{|p_\lambda|^{3/2}}{105}
 +o(|p_\lambda|^{3/2}) .
\]
The static value is finite but unknown. The leading decrease from
this value measures the strength of the long-range interaction
between the two D0-branes.

\subsection{Limits of gravitational scaling at finite matrix size}
\label{sec:gravity}
For the $\ell=2$ moment of the longitudinal momentum density
$T^{++}$, supergravity predicts
$\nu_{\rm grav}=-3/5$, hence a term proportional to $|p|^{-6/5}$
\cite{sekinoyoneya,hanadaetal2011}. Extending it to zero frequency
would make the inverse Fourier integral diverge
(section~3.2 of ref.~\cite{hanadaetal2011}).
At fixed $N$, take a normalized zero-energy state $\Omega$ in the
domain of a Hermitian probe $\mathcal O$. Let $P_0$ project onto
the entire zero-energy subspace. We exclude all zero-energy transitions
from $G_{\mathcal O}$ and assume that the total inelastic strength
$\|(1-P_0)\mathcal O\Omega\|^2$ is finite. In fixed units,
eq.~\eqref{eq:responsekernel} then gives
\[
 |p|G_{\mathcal O}(p)
 =\int_{(0,\infty)}\frac{2|p|E}{E^2+p^2}\,\mathrm d\mu_{\mathcal O}(E)
 \ \longrightarrow\ 0\qquad (p\to0).
\]
The limit follows since the weight is bounded by one and tends to zero at each $E>0$.
A nonzero leading term proportional to $|p|^{-6/5}$ would instead
make $|p|G_{\mathcal O}(p)$ diverge as $|p|^{-1/5}$. The bound
still allows a divergent static response.

The observation of a power close to the supergravity prediction
over a finite frequency interval is of particular interest at $N=2$.
The usual condition on the Euclidean time separation
$\Delta t$ for the ten-dimensional supergravity approximation
(eq.~(1.2) of ref.~\cite{hanadaetal2011}) would require
\[
 1\ll\lambda^{1/3}\Delta t\ll 2^{10/21}.
\]
There is no parametric separation between the two scales.
For $N=2$ and $\lambda=1$, Hanada et al.~\cite{hanadaetal2011}
(figure~3, left) averaged the same quadrupole correlator over
distinct index pairs. At Euclidean periods $\beta=4,5,10$ they measured
\[
 \beta\langle\widetilde T_n\widetilde T_{-n}\rangle,\qquad
 \widetilde T_n:=\frac1\beta\int_0^\beta
 \mathrm dt\,e^{-\mathrm i p_\lambda t}T_{12}^{(2)}(t),\qquad
 p_\lambda=\frac{2\pi n}{\beta}.
\]
After extrapolating the Fourier cutoff at each frequency, they
fitted the data to a power law with an additive constant and obtained $2\nu_{\rm fit}=-1.14(6)$.
The lowest nonzero frequency across these simulations was $2\pi/10$.

To test the threshold law at lower frequencies, we can use two
nonzero frequencies. Subtracting the two responses eliminates the static term,
\begin{equation}
 \lim_{p_\lambda\to0}
 \frac{\bar G(p_\lambda)-\bar G(2p_\lambda)}
 {(2^{3/2}-1)|p_\lambda|^{3/2}}=\frac1{105}.
 \label{eq:nonzero}
\end{equation}
The test requires first recovering the vacuum correlator at fixed
nonzero frequency, controlling the effects of the cutoff, periodic
fermions, the time-averaged extent bound and the omitted Pfaffian
phase. In a joint limit, the difference must be accurate to
$o(|p_\lambda|^{3/2})$.

A power law close to the supergravity prediction over a finite band
is thus compatible with the threshold law. At fixed $N$ and finite
total inelastic strength, the gravitational scaling cannot persist
down to zero frequency. For $N=2$, eq.~\eqref{eq:responseprediction}
predicts the leading frequency dependence in the strict infrared,
including its absolute coefficient. The crossover scale remains
undetermined.

\subsection{Comparison with recent bound-state studies}
\label{sec:wavecomparison}
The probability of large separation and the frequency dependence of
the response can be measured independently. Eliminating $B_{\rm can}$
between eqs.~\eqref{eq:largeseparation} and~\eqref{eq:responseprediction},
we obtain
\[
 c_G=\frac{1}{22050\sqrt2}\lim_{L\to\infty} L^9
 \int_{r>L}\|\Omega_2(x)\|^2\,\mathrm dx .
\]
Here $r=L$ corresponds to a separation $\sqrt2 L$ on commuting
configurations, and the frequency in $c_G$ is in 't Hooft units.
This relation can be tested without knowing $c$. The boundary flux
also fixes the limit on the right at $210\sqrt2$.

Sanjurjo and Zikopoulos~\cite{sanjurjozikopoulos}
use radius $2^{1/6}r$ and angular norm
squared $8S_8/9$. Bajaj and Lin~\cite{bajajlin} count both directions
at separation $\sqrt2 r$. These conventions give
\[
 |B_{\rm can}|^2=\frac{8S_8}{9}\,2^{-3/2}|C|^2
 =2^{-9/2}\frac{945g_{\rm BL}^2}{4\pi^4}.
\]
The estimates $|C|^2=286.4\pm0.2$ in eq.~(19) of ref.~\cite{sanjurjozikopoulos}
and $g_{\rm BL}=157.9136\pm0.0003$ in eq.~(2.30) of ref.~\cite{bajajlin}
give
$2672.0\pm1.9$ and $2672.86\pm0.01$, close to $1890\sqrt2\simeq2672.8636$.
The widths reflect discretization and fit variations.

Michel, Scheinpflug and Yin~\cite{michelscheinpflugyin} obtained
a variational state with squared overlap of at least $0.9999978$
with the zero-energy subspace. This lower bound implies the
existence of a zero-energy state. The overlap alone leaves the
asymptotic coefficient undetermined. Cutting off the wave
function at sufficiently large separation removes the tail with
an arbitrarily small change in norm.
They also extracted the coefficient $1890\sqrt2$ of $r^{-10}$
in the radial probability density from the three-graviton amplitude
of ref.~\cite{herderscheemaldacena} and found agreement with their
variational state over a finite range of separations (section~IV~B
and figure~1 of ref.~\cite{michelscheinpflugyin}). Their finite sum of
Gaussians falls off faster than any power at infinity. Here we
obtain the same coefficient analytically from the BFSS Hamiltonian,
without using the three-graviton amplitude as input. The two-frequency
measurement in eq.~\eqref{eq:nonzero} would test how the tail enters
the dynamics of the interacting system.

Luo~\cite{luo} studied the dissociation of the two-D0-brane bound
state by a weak Gaussian pulse of four-form flux. The analysis
uses the threshold law and large-separation estimates in the first
version of this paper together with Qi's scattering theorem~\cite{qiS}.
The weak-source limit is taken first. Under the scattering assumptions
of that analysis, the excitation probability at quadratic order in
the flux tends to zero as the pulse becomes longer at fixed pulse
area. The contribution of stable excited states falls off faster
still, so the fraction of excitations that lead to dissociation
tends to one. The tail normalization cancels in this fraction.
For the dissociation probability per pulse, however, our result in
eq.~\eqref{eq:answer} fixes the leading coefficient in eq.~(212)
of ref.~\cite{luo} through eqs.~(206) and (207) of that work.

\subsection{Comparison with the three-graviton amplitude}
\label{sec:threegraviton}\label{sec:coupling}
The leading threshold strength is proportional to $|B_{\rm can}|^2$. To compare
with the three-graviton amplitude, we need a matrix element linear
in the bound-state wave function. We therefore consider propagation
between two wave packets of the separated D0-branes and isolate the
contribution of the bound state. The continuum starts at the same
energy. Keeping the packets fixed, we remove the free external
propagators and take the energy $w$ to zero from below. Since
$w/(w-E)$ is bounded by one, tends to zero at each $E>0$ and
equals one at $E=0$, the operator $w(w-h_2)^{-1}$ converges strongly
to the projection onto the bound state. The uniqueness of the
bound state then gives a product of two factors,
one for each external state (appendix~\ref{app:dictionary}).

To calculate one of these factors, take a complex relative momentum $p$ with
$p^Tp=0$ and polarization $\varepsilon_i\varepsilon_j$ with
$\varepsilon^T\varepsilon=0$, $\varepsilon^\dagger\varepsilon=1$.
With a radial cutoff on the exchange-even wave, we project the
orbital and spin degrees of freedom onto the total singlet.
Inside the cutoff we recover the growing solution $r^2Y$ up to a
constant factor. We can therefore use the same flux calculation
as in section~\ref{sec:wardflux}. Removing the radial cutoff after
taking the energy limit, we obtain
\begin{equation}
 V_0(p,\varepsilon)=g_0(p\cdot\varepsilon^*)^2,\qquad
 g_0=\frac{S_8}{18}\sqrt{\frac{9}{8S_8}}\,B_{\rm can},\qquad
 |g_0|=2^{3/4}\pi^2 .
 \label{eq:zeroleg}
\end{equation}

This coefficient characterizes the coupling of the two-D0-brane
bound state to two separated D0-branes. Its magnitude, obtained
from BFSS quantum mechanics alone, agrees with that of the
corresponding coefficient in the three-graviton amplitude of
compactified eleven-dimensional supergravity. Herderschee and
Maldacena~\cite{herderscheemaldacena} obtained this amplitude in
the compactified matrix model. We use the normalization of
appendix~C of ref.~\cite{michelscheinpflugyin}.
The comparison concerns the magnitude of a single normalized
external-leg coefficient. Its phase, factorization of the full
complex amplitude and the matching of normalized boundary states
upon decompactification at fixed momenta remain open.

\section{Conclusion and discussion}
\label{sec:conclusion}

In the two-D0-brane sector, the long-range interaction between the
constituents of a supergraviton fixes the leading low-frequency change
in its tidal response. We have established this by determining the
leading threshold coefficient of the cumulative quadrupole transition
strength in the fully interacting system. At fixed tail amplitude,
final-state interactions leave the free-theory coefficient of the
$\epsilon^{5/2}$ threshold law unchanged. The supersymmetry algebra
relates the long-range interaction to a boundary flux, allowing us
to determine the absolute normalization of the asymptotic wave
function from the BFSS Hamiltonian without using the three-graviton
coupling. The same analysis gives a proof of the known existence
and uniqueness of the bound state independently of the supersymmetric
index.

The normalization is consistent with the phase-shift determination
and the numerical and variational results discussed in
sections~\ref{sec:ward} and~\ref{sec:wavecomparison}. From the BFSS quantum mechanics alone, we
obtain a coefficient characterizing the coupling of the bound state to
two separated D0-branes. Its magnitude agrees with that of the
corresponding coefficient in the three-graviton amplitude of
compactified eleven-dimensional supergravity. As shown in
section~\ref{sec:threegraviton}, the comparison concerns the magnitude
of a single normalized external-leg coefficient. Its phase, factorization of the
full complex amplitude and the matching of states at fixed momenta upon
decompactification remain open.

For the quadrupole in eq.~\eqref{eq:measuredoperator}, the static
response is finite and we predict a leading decrease of
$|p_\lambda|^{3/2}/105$ from its static value. The difference between
responses at two nonzero frequencies in eq.~\eqref{eq:nonzero}
eliminates the unknown static value and provides a dynamical test of
the normalized tail, complementary to direct calculations of the wave
function. More generally, at fixed $N$, after removal of the entire
zero-energy contribution, finite total inelastic transition strength
implies $|p|G_{\mathcal O}(p)\to0$. The supergravity power law
$|p|^{-6/5}$ for the quadrupole therefore cannot persist in the strict
infrared under this condition, even when it describes the response over
a finite frequency range.

For larger $N$, the relative strengths for different partitions
of the longitudinal momentum remain to be determined.
Already in the $2+1$ channel, the internal two-body Hamiltonian has a
continuum starting at the energy of its bound state. A flux calculation would have to
distinguish the configurations in which the pair remains bound from
those in which all three D0-branes separate.

The weight in the spectral integral for $|p|G_{\mathcal O}(p)$ peaks at
excitation energy $|p|$. A shift of strength to lower
energies could extend the range of gravitational scaling as $N$ grows.
Suppose the finite-strength condition above holds at each fixed $N$
and that the large-$N$ limit exists at each nonzero frequency in common
units and normalization. If this limit follows the supergravity power
law down to zero with a nonzero coefficient, the fixed-$N$ infrared
limit cannot be uniform in $N$. How the microscopic
threshold response gives way to gravitational scaling and what sets
the crossover scale remain open questions.

\acknowledgments
\href{https://chatgpt.com/}{OpenAI ChatGPT} helped develop and verify mathematical arguments and prepare the manuscript, including \LaTeX{} typesetting. \href{https://gemini.google.com/}{Google Gemini} assisted with manuscript review and revision. The author takes full responsibility for the scientific content.
\appendix
\section{Physical supercharges and rotations}
\label{app:charges}
We establish the supercharge algebra on the physical Hilbert space,
including the domains needed for the estimates below. We then use a
rotation identity to show that every zero state is a singlet and to
bound the energy in the $\mathbf{44}$ sector reached by the quadrupole.
For the $SU(2)$ average $P_G$, $D:=27$ and fermion space $\mathcal F$, put
\[
 \mathcal H:=P_G L^2(\mathbb R^D;\mathcal F),\qquad
 \mathcal C_G:=P_G C_c^\infty(\mathbb R^D;\mathcal F).
\]
Inner products are linear in the second entry. The unitary map from
canonical to barred units gives
\[
 (\mathcal U\psi)(\bar x):=2^{D/6}\psi(2^{1/3}\bar x),\qquad
 \bar h_2\mathcal U=2^{-1/3}\mathcal U h_2,\qquad
 \bar\Omega_2=\mathcal U\Omega_2 .
\]

\subsection{The supercharge algebra on physical states}\label{app:closure}
For a real spinor $v$ put
\[
 Q(v):=\sum_\alpha v_\alpha Q_\alpha,\quad P:=vv^T,\quad
 s_j:=v^T\Gamma_jv,\quad T:=\sum_i\Gamma_iP\Gamma_i .
\]
Before gauge projection the fermion algebra and antisymmetry of
$\Gamma_i\Gamma_j$ for $i\ne j$ give squared symbol $|v|^2|\xi|^2I/2$.
Summed Clifford conjugation multiplies the symmetric degrees $k=0,1,4$
of $P$ by $(-1)^k(9-2k)=9,-7,1$, respectively. Trace projection gives
\[
 T-P=\frac12\Big(|v|^2I-\sum_j s_j\Gamma_j\Big),\qquad
 \operatorname{Sym}\sum_i\Gamma_iP\Gamma_{ij}=\frac12(|v|^2\Gamma_j-s_jI),
\]
where the second identity uses
$\operatorname{Sym}(T\Gamma_j-\Gamma_jP)=\{T-P,\Gamma_j\}/2$.
Differentiating the quadratic term gives $|v|^2V_F$ and the fermionic
Gauss term, while right derivatives give the orbital Gauss term.
In the potential square, pair exchange removes degree two and the
Jacobi identity with trace invariance removes degree four,
\[
 f_{ij}^a:=f^{abc}x_{bi}x_{cj},\qquad
 \sum_a f_{[ij}^af_{kl]}^a=0,\qquad
 |v|^2V_B=\frac{|v|^2}{4}\sum_{aij}(f_{ij}^a)^2 .
\]
Thus, with $h_{\rm diff}$ from eq.~\eqref{eq:canonical},
\[
 Q(v)^2=|v|^2 h_{\rm diff}+\sum_{ai}s_i x_{ai}G_a .
\]

For $v\ne0$, ellipticity puts solutions of $Q(v)^*u=\pm\mathrm i u$
in $W^{1,2}_{\rm loc}$. Take a smooth cutoff $\chi_L:=\chi(R/L)$,
one inside $L$ and zero beyond $2L$. Testing with $\chi_L^2u$ by
local smoothing and taking imaginary parts gives
\[
 2\|\chi_Lu\|^2=|\langle u,[Q(v),\chi_L^2]u\rangle|\le C|v|L^{-1}\|u\|^2 .
\]
Thus both deficiency spaces vanish and the minimal and maximal domains
agree. Gauge invariance reduces the self-adjoint closure to $\mathcal H$.
Averaging graph approximants gives the core $\mathcal C_G$, where
$\|Q(v)u\|^2=|v|^2\|Q_\alpha u\|^2$ for each $\alpha$. Completing in
equivalent graph norms yields a common closed form
$\mathfrak h[u]:=\|Q_\alpha u\|^2$ with operator $h_2$,
\begin{equation}
 D(Q(v))=D(Q_\alpha)=D(h_2^{1/2}),\quad Q(v)u=\sum_\alpha v_\alpha Q_\alpha u,\quad Q(v)^2=|v|^2h_2\quad(v\ne0).
 \label{eq:appclosed}
\end{equation}
Only a form core is asserted for $h_2$ and $Q(0)$ is everywhere zero.
Strong commutation of each charge with its square gives
$\|h_2^{1/2}Q_\beta u\|=\|h_2u\|$ on $D(h_2)$. Thus all products
exist there and polarization gives eq.~\eqref{eq:susy}. On the energy
band $0<\epsilon\le E\le M$, the rescaled charges $Q_\alpha h_2^{-1/2}$
have anticommutator $2\delta_{\alpha\beta}$.

Gauge averaging arbitrary tests gives $h_{\rm diff}\Omega_2=0$ weakly
on the full space, hence smoothness by ellipticity. For smooth real
gauge-invariant $f$ of compact support, applying the symbol to
$Q_\alpha(f\Omega_2)=[Q_\alpha,f]\Omega_2$ gives
\begin{equation}
 \mathfrak h[f\Omega_2]=\frac12\int |\nabla f|^2|\Omega_2|^2\,\mathrm dx .
 \label{eq:appproduct}
\end{equation}
The norm sums over fermions. Cutoffs and smoothing cover bounded Lipschitz $f$. We check form convergence separately for unbounded $f$.

For Sethi and Stern's charges \cite{sethiindex} below their eq.~(2.6)
with $f^{abc}=\epsilon_{abc}$ as in their section~4, put $a:=2^{1/6}$.
The unitary $(Uu)(x):=a^{27/2}u(ax)$ preserves $\mathcal C_G$ and
$a^2=2a^{-4}=\sqrt2 a^{-1}$ matches the kinetic, quartic and fermion
terms. Thus for closed charges and their squares,
\[
 h_2U=a^2UH_{\rm SS},\qquad Q_\alpha U=aUQ_{\alpha,\rm SS}.
\]

\subsection{Rotational invariance of zero-energy states and the quadrupole bound}\label{app:rotations}\label{app:radialbmn}
Following Hasler and Hoppe \cite{hhspin} (Lemma~2(c), $d=9$),
use the Hermitian multipliers
\[
\begin{aligned}
 \tau_\alpha&:=\sum_{a\beta}\left[\frac{x_{a1}\Gamma_2-x_{a2}\Gamma_1}{16}
 +\frac1{56}\sum_{l=3}^9 x_{al}\Gamma_l\Gamma_1\Gamma_2\right]_{\alpha\beta}\theta_\beta^a,\\
 \Xi_\alpha&:=\sum_{ai\beta}x_{ai}(\Gamma_i)_{\alpha\beta}\theta_\beta^a .
\end{aligned}
\]
The bracketed matrix $A^a$ gives the orbital and spin terms through
\[
 \operatorname{tr}(\Gamma_k^TA^a)=x_{a1}\delta_{k2}-x_{a2}\delta_{k1},
 \qquad \sum_k\Gamma_k\partial_{x_{ak}}A^a=\Gamma_1\Gamma_2/4 .
\]
Potential traces vanish (odd Clifford degree at most five), so on the core
\[
 \sum_\alpha\{Q_\alpha,\tau_\alpha\}=J_{12}^{\rm rot}
 =\sum_a\left(x_{a1}p_{a2}-x_{a2}p_{a1}
 -\frac{\mathrm i}{4}(\theta^a)^T\Gamma_1\Gamma_2\theta^a\right).
\]
The fermion algebra gives
\[
\begin{aligned}
 R_{(12)}^2&:=\sum_a(x_{a1}^2+x_{a2}^2),\qquad \sum_\alpha\Xi_\alpha^2=8R^2,\\
 \sum_\alpha\tau_\alpha^2&=\frac{R_{(12)}^2}{32}+\frac{R^2-R_{(12)}^2}{392}\le\frac{R^2}{32}.
\end{aligned}
\]
Rotation symmetry preserves zero energy in each $J_{12}^{\rm rot}=m$
component $u_m$ ($2m$ integral). For $v_L=\chi_Lu_m$, Cauchy--Schwarz gives
\[
\begin{aligned}
 |m|\|v_L\|^2&\le 2\Big(\sum_\alpha\|[Q_\alpha,\chi_L]u_m\|^2\sum_\beta\|\tau_\beta v_L\|^2\Big)^{1/2}\\
 &\le C\|\mathbf1_{L<R<2L}u_m\|\,\|u_m\|\to0 .
\end{aligned}
\]
Only $m=0$ survives in each plane. Thus all physical zero states are Spin(9) singlets, independently of moments or uniqueness.

For a highest-weight $\mathbf{44}$ test vector $\eta$ supported away
from zero, $m=2$. Pairing with $R^{-2}\eta$ and integrating by parts
gives, for $a:=\|R^{-1}\eta\|$,
\[
 \begin{aligned}
 2a^2&=\sum_\alpha\left(2\operatorname{Re}\langle Q_\alpha\eta,R^{-2}\tau_\alpha\eta\rangle
 +\langle 2\mathrm i R^{-4}\Xi_\alpha\eta,\tau_\alpha\eta\rangle\right)\\
 &\le 2(16\mathfrak h[\eta])^{1/2}a/\sqrt{32}+2\sqrt8\,a^2/\sqrt{32}
 =\sqrt{2\mathfrak h[\eta]}\,a+a^2 ,
 \end{aligned}
\]
where $[Q_\alpha,R^{-2}]=2\mathrm i R^{-4}\Xi_\alpha$. The highest-weight
projection has rank one in each $\mathbf{44}$ and acts as the identity
on multiplicities. Its normalized Haar average is $I/44$ by Schur's
lemma. Rotation invariance of both forms thus gives on the entire
$\mathbf{44}$ sector $\mathcal H_{44}$
\begin{equation}
 \mathfrak h[\eta]\geq \frac12\|R^{-1}\eta\|^2\quad(\eta\in\mathcal H_{44}\cap D(h_2^{1/2})).
 \label{eq:apphardy44}
\end{equation}
Gauge and rotation projections preserve the core. Cutting out $R<\epsilon$ produces an error of
$O(\epsilon^{D-2})$ in squared charge commutator norm there, giving form
density. Apply the bound to differences and use closedness of $R^{-1}$.
The coefficient is $1/4$ in barred units at $N=2$. This gives no
uniform gap.

To determine the orbital angular momentum at large separation, we use
the singlet condition in the transverse ground state. The spherical
harmonic of the relative coordinate must combine with a neutral
fermion state to give zero total angular momentum.
The neutral fermions $\zeta_\alpha:=\theta^3_\alpha$ have generators
$-\mathrm i\zeta^T\Gamma_{ij}\zeta/4$ \cite{hlt}. Pairing opposite
spinor weights yields Fock weights with eight independent signs $\epsilon_\sigma$,
\[
 \frac12\sum_\sigma\epsilon_\sigma w_\sigma,\qquad
 w_\sigma:=(1,\sigma_1,\sigma_2,\sigma_3)/2,\qquad
 \sigma\in\{\pm1\}^3.
\]
The highest weights $(2,0,0,0)$, $(1,1,1,0)$ and $(3/2,1/2,1/2,1/2)$
each occur once and have no simple-root successor. The Weyl dimension
product for the positive roots $e_i,e_i\pm e_j$ gives dimensions
$44,84,128$, exhausting 256. With Weyl vector $\rho_{\rm W}=(7,5,3,1)/2$
the Casimir $(\lambda_{\rm hw},\lambda_{\rm hw}+2\rho_{\rm W})$ is 18
for each highest weight.
Only the $\mathbf{44}$ occurs in the harmonics on $S^8$, selecting
$\ell=2$. Equal Casimirs fix the radial spin term in
appendix~\ref{app:fulltail}.

\section{The wave function at large separation}
\label{app:threshold}
We derive the large-separation form of a physical zero-energy wave
function with an error bound sufficient for the quadrupole transition
strength. Virtual transverse excitations contribute at the same order
as the centrifugal energy and must be retained. We then show that the
tail amplitude cannot vanish for a nonzero zero-energy state.

\subsection{The Hamiltonian near commuting matrices}
\label{app:valleyform}
Use the canonical array $x$ of section~\ref{sec:su2}, $\gamma^i:=\Gamma_i$ and the closed form $\mathfrak h$ of $h_2$, polarized as $\mathfrak h(\phi,u)$. Exterior domains use the form closure of smooth physical tests compactly supported there (appendix~\ref{app:closure}). For the eigenvalues of $xx^T$ in decreasing order, define the valley by
\[
 V_B=\sum_{a<b}\lambda_a\lambda_b\le2\delta_v^2t^2,\qquad
 0<\delta_v\le1/20,
\]
where $t:=R^2$. Indeed $V_B$ in eq.~\eqref{eq:canonical} sums the squared areas spanned by pairs of rows of $x$. Since $\lambda_1\ge t/3$, we have
\[
 \lambda_2+\lambda_3\le6\delta_v^2t,\qquad
 \lambda_1-\lambda_2\ge(1-12\delta_v^2)t.
\]
Choose the leading eigenline as third axis. The rows are $(w_1,w_2,y)$ with $y=rn$, $r^2=\lambda_1$, $w_a\perp n$. With $w=[w_1,w_2]$ and $W_f:=w^Tw$, eq.~\eqref{eq:extent_shape} gives the potential. The eigenvalue bounds above imply $|w|^2=\lambda_2+\lambda_3$ and $|w|\le3\delta_v r$.
Physical functions on the slice $r^2>\lambda_{\max}(W_f)$ are equivariant under $\operatorname{diag}(O,\det O)$, $O\in O(2)$, including axis reversal.

A displacement $v\perp n$ of $y$ induces $-n(w_a\cdot v)/r$ in $dw_a$. Including two rotations of the color axis gives the tangent block
\[
 M\coloneqq \begin{pmatrix}rI&-r^{-1}w^T\\-w&I\end{pmatrix},\quad
 M^{-T}=\begin{pmatrix}r^{-1}S_{\rm sl}&r^{-1}S_{\rm sl}w^T\\r^{-2}wS_{\rm sl}&I+C_{\rm sl}\end{pmatrix},
\]
with $S_{\rm sl}:=(I-W_f/r^2)^{-1}$, $C_{\rm sl}:=r^{-2}wS_{\rm sl}w^T$. Radial and covariant fiber displacements are orthogonal to this block. Identifying both orientations gives axis volume $2\pi$, so
\[
 j:=\det M=r^2\det(I-W_f/r^2),\qquad a:=\sqrt j,\qquad
 \mathcal T f=(2\pi)^{-1/2}a^{-1}f .
\]

Write $w_a=\sum_{I=1}^8\boldsymbol e_I z_{Ia}$ in an orthonormal frame transverse to $n$. With $\partial_i:=\partial/\partial y_i$ and $\Pi_n:=I-nn^T$, define
\[
 D_i\coloneqq \partial_i-\sum_{aIJ}(\boldsymbol e_I\cdot\partial_i \boldsymbol e_J)z_{Ja}\partial_{z_{Ia}},
 \quad L_\perp\coloneqq-\mathrm i\Pi_n D .
\]
Write $D^2:=\sum_iD_i^2$. The connection has zero fiber divergence. Hence $D_i^*=-D_i$ and projection gives $(\Pi_nD)_i^*=-(\Pi_nD)_i+8n_i/r$. With $\zeta:=\theta^3$, Gauss' law fixes the momenta mixing the third row with rows $a=1,2$,
\[
 L_{3a}:=-\mathrm i(x^3\cdot\partial_{x^a}-x^a\cdot\partial_{x^3})
 =-\Sigma_a,\qquad \Sigma_a:=\mathrm i\sum_\alpha\theta_\alpha^a\zeta_\alpha .
\]
Applying $M^{-T}$ to $(-\Sigma,L_\perp)$ and conjugating by $a^{-1}$ gives
\begin{align}
 \mathfrak h[\mathcal T f]={}&\frac12\int\bigl(|(\partial_r-\partial_r\log a)f|^2+
 |(\partial_w-\partial_w\log a)f|^2\nonumber\\
 &+|r^{-1}S_{\rm sl}(w^TL_\perp-\Sigma)f|^2
 +|(I+C_{\rm sl})L_\perp f-r^{-2}wS_{\rm sl}\Sigma f|^2\bigr)\,dy\,dw\nonumber\\
 &
 +\langle f,(V_B+V_F)f\rangle .\label{eq:valleyfull}
\end{align}

Angular transport preserves $a$. For the radial and fiber Laplacian $\Delta$, integration by parts gives
\[
 V_j:=\frac{\Delta a}{2a}=\frac{\Delta j}{4j}-\frac{|\nabla j|^2}{8j^2}
 =-4r^{-2}+E_j,\qquad |E_j|\le C_{\delta_v}|w|^2r^{-4}.
\]
Indeed $j=r^2-|w|^2+\det W_f/r^2$, so $\Delta j=18-32+O(|w|^2/r^2)$ and $|\nabla j|^2=4r^2+O(|w|^2)$ on $|w|<6\delta_vr$, where $j$ is comparable to $r^2$.

Using $(I+C_{\rm sl})w=wS_{\rm sl}$ and $S_{\rm sl}W_f S_{\rm sl}/r^2=S_{\rm sl}^2-S_{\rm sl}$, the angular squares integrate over the fast fiber to
\[
 \langle L_\perp f,G_{\rm sl} L_\perp f\rangle_f+\langle\Sigma f,A_g\Sigma f\rangle_f
 -2\operatorname{Re}\langle L_\perp f,E_g\Sigma f\rangle_f,
\]
where
\[
 G_{\rm sl}:=I+3C_{\rm sl}+2C_{\rm sl}^2,\quad
 A_g:=r^{-2}(2S_{\rm sl}^2-S_{\rm sl}),\quad E_g:=2r^{-2}wS_{\rm sl}^2 .
\]
Appendix~\ref{sec:kmpair} needs all three. For lower bounds use $G_{\rm sl}\ge I$, $A_g\ge r^{-2}I$ before splitting the state and keep the mixed term, with $\|E_g\|\le C|w|r^{-2}$.

\subsection{Cancellation of the inverse-square interaction and exterior bounds}
\label{app:fastgap}
At $\omega:=\sqrt2r$, $\psi_{\rm ch}:=(\theta^1+\mathrm i\theta^2)/\sqrt2$, filling the eight negative modes cancels the zero-point energy, giving
\[
\begin{aligned}
 F_B&:=-\Delta_w/2+r^2|w|^2,\qquad B_f:=\omega\psi_{\rm ch}^\dagger(n\cdot\gamma)\psi_{\rm ch},\\
 F&:=F_B+B_f=\omega(N_B+N_{F,\mathrm{ex}})\ge\omega(1-J_0J_0^*),\\
 J_0&:=\varphi_r\chi(n),\qquad \varphi_r:=(\omega/\pi)^4\exp(-\omega|w|^2/2).
\end{aligned}
\]
Here $J_0$ inserts the vacuum on the neutral module and the numbers count excitations. The occupied determinant $\chi$ has residual charge $8-\psi_{\rm ch}^\dagger\psi_{\rm ch}=0$. Spin(9) transports it as a real volume with $\langle\chi,d\chi\rangle=0$ since Spin(8) preserves orientation.

Reflection $\operatorname{diag}(1,-1,-1)$ acts by $U_2U_3$. For $\gamma^9=\operatorname{diag}(I_8,-I_8)$ and $\gamma^8$ exchanging blocks, take
\[
 U_a:=\prod_{\alpha=1}^{16}\sqrt2\theta_\alpha^a,\qquad
 \chi(\boldsymbol e_9)=\psi_{\rm ch,9}^\dagger\cdots\psi_{\rm ch,16}^\dagger|0\rangle.
\]
Transport to the opposite pole gives eight minus signs and particle--hole reordering gives $(-1)^{8+\cdots+15}=1$. Hence $\chi(-n)=U_2\chi(n)$ and $p(-y)=U_3p(y)$ for the neutral coefficient. Reordering the eight pairs in the neutral $2\pi$ rotation gives
\[
 \prod_{a=1}^8 2\zeta_a\zeta_{a+8}=(-1)^{28}U_3=U_3 ,
\]
even on $44\oplus84$ and odd on $128$.

For valley-supported $f$ take $J_c:=\chi_cJ_0/\|\chi_c\varphi_r\|$ with a smooth cutoff in $|w|/r$ from one to zero between $4\delta_v$ and $5\delta_v$. Write $f=J_cp+q_f$, $J_c^*q_f=0$. On the cutoff shell $\exp(-c\delta_v^2r^3)$ dominates polynomial losses including normalization derivatives. For every $k$,
\[
 \|J_c-J_0\|_f+\|FJ_c\|_f+\sum_{j=1}^2r^j\|D^j(J_c-J_0)\|_f=O(r^{-k}).
\]
Thus the gap on $q_f$ is at least $\omega(1-\|J_c-J_0\|_f^2)$. Since $B_f\ge-8\omega$, the energy
\[
 \mathcal E_q:=\int\langle q_f,Fq_f\rangle_fdy
 \ge c_g\int r\|q_f\|_f^2dy\qquad(c_g>0)
\]
also controls the $F_B$ form, including normal derivatives and $rwq_f$.

In units of $r^{-2}$ the measure gives $-4$ and the Gaussian $1$ by $\partial_r\varphi_r=(4-\omega|w|^2/2)\varphi_r/r$ and variance $8/\omega^2$ of $|w|^2$. The angular derivative of $\chi$ has squared norm half that of the projector $(1-n\cdot\gamma)/2$ differentiated in Hilbert--Schmidt norm, hence $16/r^2$, giving $8$. Each charged color has covariance $I/2$, so $J_0^*\Sigma_a^2J_0=4I$, giving $4$ together. Independent Gaussians give $\langle\det W_f\rangle=(64-8)/(4\omega^2)=7/r^2$.
The transverse Yukawa term cancels the sum $16/r^2$ at second order for every neutral polarization. With $w_{aI}:=z_{Ia}$ and $\gamma_\perp^I:=\boldsymbol e_I\cdot\gamma$, it reads
\[
 B_Y\coloneqq \mathrm i\sqrt2\sum_{I=1}^8(w_{1I}\theta^2-w_{2I}\theta^1)^T\gamma_\perp^I\zeta.
\]
The vacuum mean square of each coefficient of $w_{aI}$ is $8I$ by the fermion algebra and orthogonality of $\gamma_\perp^I$. The variance $1/(2\omega)$ of each independent coordinate gives $K_0^*K_0=64I/\omega$ for $K_0:=B_YJ_0$. One boson and one fermion give $FK_0=2\omega K_0$. Thus completing the square subtracts $K_0^*F^+K_0=16r^{-2}I$, with $F^+$ the inverse on excited states and zero on the vacuum.

To bound errors, use $J_c^*D_iJ_c=0$ and $\|D^jJ_c\|_f\le Cr^{-j}$ for $j=1,2$ by smoothness and Gaussian scaling. Differentiating $J_c^*q_f=0$ next to $\partial_i p$ and integrating by parts next to $D_iJ_c$ bounds the kinetic cross term by Young's inequality and the gap as follows.
\[
 \eta\mathcal E_q+C_\eta\int(r^{-3}|\nabla p|^2+r^{-5}|p|^2)dy.
\]
The Gauss and quartic columns are $O(r^{-2})$, giving this bound without gradients and nonnegative complement diagonals. Only $E_j$ mixes sectors in $V_j$, with column $O(r^{-5})$ giving $r^{-11}$ instead of $r^{-5}$. Its full potential is bounded below by $-Cr^{-2}$. The $F$ cross term decays rapidly by the cutoff estimate. On $q_f$, $|w|\le5\delta_vr$ bounds the Yukawa form by $C\delta_v\mathcal E_q$.
Parity kills both vacuum diagonals of $B_Y$ and the angular mixed term. Using $\|E_g\Sigma J_c\|_f=O(r^{-5/2})$ and moving $E_g$ to the vacuum side in the last estimate gives
\begin{align*}
 |\langle L_\perp q_f,E_g\Sigma q_f\rangle_f|&\le\eta\|L_\perp q_f\|_f^2+C_\eta\delta_v^2r^{-2}\|q_f\|_f^2,\\
 |\langle L_\perp q_f,E_g\Sigma J_cp\rangle_f|&\le\eta\|L_\perp q_f\|_f^2+C_\eta r^{-5}|p|^2,\\
 |\langle L_\perp(J_cp),E_g\Sigma q_f\rangle_f|&\le\eta\langle q_f,Fq_f\rangle_f+C_\eta(r^{-6}|\nabla p|^2+r^{-8}|p|^2).
\end{align*}

For $K_c:=B_YJ_c$ odd boson parity and one fermion excitation ensure $F\ge2\omega$ in its sector. Hence $K_c^*F^+K_c\le K_c^*K_c/(2\omega)\le(16+\tau)r^{-2}I$ far out. For $0<\tau<1/10$ choose first $\eta$ small, then $\delta_v$ small and $R_*$ large. For $r\ge R_*$ this yields
\[
\begin{aligned}
 \mathfrak h[\mathcal T f]&\ge\frac{1-\tau}{2}(\|\nabla p\|^2+\|Dq_f\|^2)
 +(16-\tau)\|r^{-1}p\|^2\\
 &\quad +(1-\tau)\mathcal E_q+2\operatorname{Re}\int\langle q_f,K_cp\rangle_fdy.
\end{aligned}
\]
Completing the square against $(1-3\tau)F$ costs at most $(16+\tau)/(1-3\tau)$ in units of $r^{-2}$ since $K_c$ has no vacuum component. Thus with $c_\tau:=(50\tau-3\tau^2)/(1-3\tau)$,
\begin{equation}
 \mathfrak h[\mathcal T f]\ge\frac{1-\tau}{2}(\|\nabla p\|^2+\|Dq_f\|^2)-c_\tau\|r^{-1}p\|^2+2\tau\mathcal E_q .\label{eq:retainedgap}
\end{equation}
We retain part of the transverse excitation energy to absorb the
localization error and to bound the excited component of the
wave function at large separation.

For compact exterior $p$, radial integration by parts gives
\[
 \frac12\int r^8|\partial_r p|^2drdn-\frac{49}{8}\int r^6|p|^2drdn
 =\frac12\int r^8|\partial_r p+7p/(2r)|^2drdn\ge0.
\]
For a singlet only the $44$ in $44\oplus84\oplus128$ pairs with a spherical harmonic (appendix~\ref{app:radialbmn}). Thus $p=b(r)Y(n)$ in eq.~\eqref{eq:Yangular} and $-\Delta_{S^8}Y=18Y$ adds $9$ to $49/8$.

Set $F_s:=V_B/R^4$, $(\eta_v,\eta_e):=(\cos\vartheta,\sin\vartheta)$ with $\vartheta$ increasing smoothly from zero to $\pi/2$ for $1<F_s/\delta_v^2<2$ and constant outside. From $\nabla V_B=2(tI-xx^T)x$ and homogeneity, $|\nabla F_s|^2\le8F_s/R^2$. The Ismagilov--Morgan--Simon (IMS) localization error is thus at most $C\delta_v^{-2}R^{-2}$ on the transition shell. There $\det W_f\le|w|^4/4$ implies $|w|\ge\delta_vr/2$.
Split the error by $\eta_v^2+\eta_e^2=1$. On $\mathrm{supp}\,\eta_e$, $V_B+V_F\ge\delta_v^2R^4-CR$ suffices. For $f=\mathcal T^{-1}(\eta_vu)$ the Gaussian bounds the error by
\[
 C\delta_v^{-2}\int r^{-2}\big(\mathrm e^{-c\delta_v^2r^3}|p|^2+\|q_f\|_f^2\big)dy.
\]
Increase $R_*$ so the excited part uses at most $\tau\mathcal E_q$, the vacuum part $\tau\|p/r\|^2$. The remaining $\tau\mathcal E_q$ controls $r^{-2}$ with coefficient $\tau c_gR_*^3$. Since $R\ge r$, fast orthogonality gives the exterior coefficient $(1-\tau)c_0-c_\tau-\tau$ for $c_0=49/8$ or $121/8$. Here support beyond $2\sqrt{1+9\delta_v^2}R_*$ keeps $p$ away from $R_*$. Choosing $\tau$ small and closing the form gives
\begin{equation}
 \mathfrak h[u]\ge c\|R^{-1}u\|^2,\qquad c<49/8\quad\text{(all physical states)},\qquad c<121/8\quad\text{(singlets)}.\label{eq:exteriorhardy}
\end{equation}

\subsection{The power-law tail of the full wave function}
\label{app:twobodygraph}\label{app:fulltail}
For $u_0\in\ker h_2$ let $u:=\eta w_L\chi_Mu_0$ with smooth exterior cutoff $\eta$ equal to one far out, $w_L:=R^\alpha(1+R/L)^{-\alpha}$ and smooth nonincreasing $\chi_M:=\chi(R/M)$ cutting off between $M$ and $2M$. Choose $1<\alpha<11/2$, $\alpha^2/2<c<121/8$. Since $0\le w_L'\le\alpha w_L/R$ and $w_L\le L^\alpha$ with $w_L'\chi_M'\le0$, eqs.~\eqref{eq:appproduct} and~\eqref{eq:exteriorhardy} leave only the fixed collar and outer shell, giving
\[
 (c-\alpha^2/2)\|R^{-1}u\|^2\le (C_{\alpha,\eta}+CL^{2\alpha}M^{-2})\|u_0\|^2.
\]
Let $M\to\infty$ before $L\to\infty$. By monotone convergence and singlet invariance (appendix~\ref{app:rotations}), $\|R^{m/2}u_0\|\le C_m\|u_0\|$ for $0<m=2\alpha-2<9$.

Assume finite positive moments below $m$, initially $m=9$. Resolve the state as
\[
 \mathcal T^{-1}(\eta_v\Omega_2)=J_cbY+q_f,\qquad
 \|u\|_s^2:=\int_{R_*}^\infty r^{8+2s}\|u(r,\cdot)\|^2\,dr .
\]
Here $L_s^2$ uses the angular and fast norm at each $r$. Then $b\in L_s^2$ for $2s<m$. For $v_M:=\widetilde\eta_0(r)r^a\chi(r/M)$ with fixed inner cutoff, $a\ge0$, $2a-2<m$, bounded $\nabla r$ and $r\nabla\eta_v$ give
\[
 \mathfrak h[\eta_vv_M\Omega_2]\le
 C_a\left(1+\int_{R>R_*}R^{2a-2}|\Omega_2|^2dx\right).
\]
Before IMS choose $(1-\tau)49/8>c_\tau$ in eq.~\eqref{eq:retainedgap}. Radial Hardy then leaves control of $r^{1/2}v_Mq_f$. Off the valley the same estimate with $\eta_e\eta_0(R)R^a\chi_M$ controls $R^{a+2}\eta_e\eta_0\chi_M\Omega_2$ by quartic growth beyond the inner cutoff $\eta_0$. Fatou gives
\[
 q_f\in L_s^2\ (2s<m+3),\qquad W^s\eta_e\Omega_2\in L^2\ (2s<m+6).
\]

To avoid differentiating $q_f$ we test the BPS equations in the variables $x_F=2^{1/6}x^T$ of ref.~\cite{fghhy}, transforming $b,q_f$ unitarily. Thus $h_2=2^{-2/3}H_F$ with kinetic term $-\Delta_{x_F}$.
Use $r_F:=2^{1/6}r$ and the corresponding transformed $b,q_f$ only in this calculation. Write $x_F=r_F n\hat c^T+r_F^{-1/2}z$ with color unit vector $\hat c$, $z\hat c=0$ and $n^Tz=0$. For $X:=dx_F$, $\Pi_c:=I_3-\hat c\hat c^T$, $u:=\Pi_cX^Tn$, $v:=\Pi_nX\hat c$, differentiation of the constraints gives
\begin{align*}
 d r_F&=n^TX\hat c,\qquad d\hat c=(I-r_F^{-3}z^Tz)^{-1}(r_F^{-1}u+r_F^{-5/2}z^Tv),\\
 dn&=(I-r_F^{-3}zz^T)^{-1}(r_F^{-1}v+r_F^{-5/2}zu),\\
 dz&=r_F^{1/2}\Pi_n X\Pi_c+\frac{z}{2r_F}d r_F-z\,d\hat c\,\hat c^T-n\,dn^Tz.
\end{align*}
On $|z|\le\delta r_F^{3/2}$, $\delta<1$, the transverse inverses are bounded by $(1-\delta^2)^{-1}$. Subtracting the identity and using $dM^{-1}=-M^{-1}(dM)M^{-1}$ shows that replacing $d\hat c,dn$ by $r_F^{-1}u,r_F^{-1}v$ introduces errors of order $O(r_F^{-5/2})$ times polynomials in $z$, also in $dz$ and after one angular or fast derivative. The radial differential is exact.

The sixteen normal coordinates dilate by $f_z=r_F^{-4}f_w(r_F,n,r_F^{-1/2}z)$. The Cartesian wave function is proportional to $r_F^3a_0^{-1}f_z$, with $a_0=\det(I-r_F^{-3}z^Tz|_{\hat c^\perp})^{1/2}$. Logarithmic differentiation bounds the radial and fast derivatives of $\log a_0$ by $Cr_F^{-4}|z|^2$ and $Cr_F^{-3}|z|$, respectively. Conjugating eq.~\eqref{eq:charges} by this factor, up to an overall normalization of the zero equation, gives
\begin{align}
 \widetilde Q_\alpha&=r_F^{1/2}Q^{(0)}_\alpha+C_\alpha\partial_{r_F}
 +r_F^{-1}(Q^{(1)}_\alpha+3C_\alpha)+r_F^{-5/2}\mathcal E_{Q,\alpha}(r_F),\label{eq:testcharge}\\
 C_\alpha&\coloneqq -\mathrm i\zeta_\beta(n\cdot\gamma)_{\beta\alpha},\nonumber\\
 Q^{(0)}_\alpha&\coloneqq -\mathrm i\theta_\beta^A\gamma^i_{\beta\alpha}(\Pi_n)_{ij}(\Pi_c)_{AB}\partial_{z_j^B}
 +\theta_\beta\cdot(\hat c\times z_i)n_j(\gamma^{ji})_{\alpha\beta},\nonumber\\
 Q^{(1)}_\alpha&\coloneqq \theta_\beta^A\gamma^i_{\beta\alpha}
 (\hat c_B n_i L_{BA}+\hat c_A n_j L_{ji}-\frac{\mathrm i}{2}\hat c_A n_i z_j^B\partial_{z_j^B})\nonumber\\
 &\quad+\frac12\theta_\beta\cdot(z_i\times z_j)(\gamma^{ij})_{\alpha\beta}.\nonumber
\end{align}
Here $\zeta=\theta\cdot\hat c$, $\gamma^{ij}=[\gamma^i,\gamma^j]/2$, and with $x_s^B=(x_F)_{sB}$ the horizontal rotations use
\[
 \mathrm iL_{BA}=\sum_s(x_s^B\partial_{x_s^A}-x_s^A\partial_{x_s^B}),\qquad
 \mathrm iL_{st}=\sum_A(x_s^A\partial_{x_t^A}-x_t^A\partial_{x_s^A}).
\]
The Euler term comes from $z\,dr_F/(2r_F)$, $3C_\alpha/r_F$ from the density. The interaction is exactly quadratic, so the remainder has only multiplication and first angular and fast derivatives. Its coefficients and their first such derivatives have uniform polynomial bounds in $z$. Thus in finitely many angular frames its adjoint and that of $Q^{(1)}$ act on Gaussian tests with uniformly bounded norms.

Set $U:=J_0Y$, $P_f:=J_0J_0^*$. In dilated variables $J_0$ is independent of $r_F$. The leading charge square (appendix~\ref{app:closure}) is proportional to the fast Hamiltonian at zero residual charge. Thus $Q^{(0)}_\beta$ annihilates $U$ and, by anticommutation, $C_\alpha U$. Since $C_\alpha^*C_\alpha=I/2$ for each $\alpha$ and $Y$ has unit
norm on $S^8$, we have
\[
 \sum_{\alpha=1}^{16}\int_{S^8}\|C_\alpha U(n)\|_f^2\,\mathrm dn
 =8\int_{S^8}\|Y(n)\|^2\,\mathrm dn=8 .
\]
To project $Q^{(1)}_\beta$ onto the vacuum, replace orbital
rotations on the singlet by minus their fermionic counterparts.
At $\hat c=(0,0,1)$ the fast-fermion covariance gives
\[
 M_{3a}=-\mathrm i\sum_\gamma\zeta_\gamma\theta_\gamma^a,\qquad
 P_f\sum_{AB}\theta_\alpha^A\hat c_BM_{BA}U=\mathrm i\zeta_\alpha U .
\]
Thus color contributes $C_\beta U$. The fast spatial spin compresses to zero by the vanishing trace of the antisymmetric gamma product. For the neutral spin set
\[
\begin{aligned}
 M_{st}^{\parallel}&\coloneqq -\mathrm i\zeta_\alpha\gamma^{st}_{\alpha\gamma}\zeta_\gamma/4,\qquad S_M\coloneqq \sum_{ut}(M_{ut}^{\parallel})^2,\\
 \mathcal K_\beta&\coloneqq -\zeta_\alpha\gamma^t_{\alpha\beta}n_sM_{st}^{\parallel}.
\end{aligned}
\]
Transverse rotations annihilate the Spin(8) singlet at fixed $n$. With $\gamma_n=n\cdot\gamma$, antisymmetrizing gives
\[
 (\mathcal K\gamma_n)_\beta U=\frac12\zeta_\alpha\gamma^{ut}_{\alpha\beta}M_{ut}^{\parallel}U .
\]

The remaining spin contraction follows from a commutator. For
$u\ne t$ we have
\[
 \mathrm i[\zeta_\alpha,M_{ut}^{\parallel}]
 =\gamma^{ut}_{\alpha\gamma}\zeta_\gamma/2,\qquad
 (\gamma^{ut})^2=-I .
\]
Summing over the 72 ordered pairs gives
\[
 \mathrm i[\zeta_\alpha,S_M]=\gamma^{ut}_{\alpha\gamma}\zeta_\gamma M_{ut}^{\parallel}-18\mathrm i\zeta_\alpha .
\]
The Casimir $S_M/2$ equals 18 on the $44$ of $U$ and the odd $128$ of $\zeta_\beta U$ (appendix~\ref{app:radialbmn}). The commutator therefore vanishes on $U$. Transposing $\gamma^{ut}$ gives $(\mathcal K\gamma_n)_\beta U=-9\mathrm i\zeta_\beta U$, hence $\mathcal K_\beta U=9C_\beta U$. The Gaussian gives $P_f(z\cdot\partial_z)U=-8U$ and the transverse quadratic contraction vanishes by color antisymmetry. Thus $P_fQ^{(1)}_\beta U=(1+9-4+0)C_\beta U$. Including the density gives $9C_\beta U$.

Test eq.~\eqref{eq:testcharge} against $C_\alpha J_cY$ times compact radial tests, summing over $\alpha$. Fast symmetry removes the leading term up to cutoff errors. By $J_c^*\partial_{r_F}J_c=0$ the vacuum gives $8b'+(48+24)b/r_F$ to this accuracy. Orthogonality gives exactly
\[
 \sum_\alpha\langle C_\alpha J_cY,C_\alpha\partial_{r_F} q_f\rangle
 =-8\langle(\partial_{r_F} J_c)Y,q_f\rangle .
\]
Moving angular and fast derivatives onto the tests costs at most $Cr_F^{-1}\|q_f\|$ in the remaining complement terms. Cutoff derivatives and the source $[Q_\alpha,\eta_v]\Omega_2$ sample Gaussian tails at $|z|\gtrsim r_F^{3/2}$. Normalization derivatives in $\partial_{r_F}J_c$ inherit the same exponential suppression, so shell norms suffice for all weights. This also permits removal of auxiliary compact fast cutoffs. Dividing by eight and restoring canonical units gives
\begin{equation}
 b'+9b/r=h_b,\qquad |h_b(r)|\le Cr^{-1}\|q_f(r)\|+Cr^{-5/2}|b(r)|+|h_c(r)|,
 \label{eq:radialtail}
\end{equation}
where $h_c\in L^2_s$ for every fixed $s$.
The test adjoint of $\partial_r$ is $-\partial_r-8/r$. Thus $b$ is locally absolutely continuous.

Equation~\eqref{eq:radialtail} gives $h_b\in L_s^2$ for $2s<m+5$. For $t:=\log(r/R_*)$, $a_b:=r^9b$, $j_b:=r^{10}h_b$,
\[
 \frac{da_b}{dt}=j_b,\qquad \int r^{2\delta}|j_b|^2dt=\|h_b\|_{11/2+\delta}^2,
 \quad 0<\delta<(m-6)/2 .
\]
Cauchy--Schwarz gives $j_b\in L^1(dt)$ and $a_b\to B_{\rm can}$. Integrating from infinity convolves $r^\delta j_b$ with a one-sided exponential of $L^1$ norm $1/\delta$, so
\[
 \|b-B_{\rm can}r^{-9}\|_{9/2+\delta}\le\delta^{-1}\|h_b\|_{11/2+\delta}.
\]

Thus for $m=9$, using $1-\eta_v\le\eta_e$, $r\le R\le\sqrt{1+25\delta_v^2}r$ on both column and valley supports and the exterior cutoff of section~\ref{sec:tails},
\begin{equation}
 \Omega_2=\mathcal T J_c\chi_{\rm out}B_{\rm can}r^{-9}Y+\delta\Omega,
 \qquad W^s \delta\Omega\in L^2\quad(0\le s<6).
 \label{eq:fulltail}
\end{equation}
If $B_{\rm can}=0$ the same estimates increase $m$ to $m+3$, hence give all moments by iteration. Otherwise $r^8r^{-18}$ gives logarithmic divergence of both ninth moments by comparability. The cross term is integrable with weights $4,5$ on the leading term and remainder.
\subsection{Nonvanishing of the tail at zero energy}
\label{app:nonvanishing}
If $B_{\rm can}(\Omega)=0$, every $x^\alpha\Omega$ is in $L^2$. If all are in $H^s$, gauge averaging and the polynomial potentials give on arbitrary tests
\[
 \Delta(x^\alpha\Omega)=2x^\alpha(V_B+V_F)\Omega+[\Delta,x^\alpha]\Omega\in H^{s-1}.
\]
Thus Fourier transformation raises $s$ by one, starting at zero. Sobolev embedding makes $\Omega$ Schwartz. We will express it as a supercharge acting on a function of polynomial growth.

Use the octonionic realization of ref.~\cite{octcharge}, with the following conventions for eq.~\eqref{eq:charges}. For $i=1,\ldots,7$ let $A_i$ denote left multiplication by the imaginary unit $e_i$ on the octonions, with real unit $e_8$. Thus $A_i^T=-A_i$, $A_i e_8=e_i$, $\{A_i,A_j\}=-2\delta_{ij}$, and $C_{ijk}=e_i^TA_je_k$ is alternating. Choose
\[
 \Gamma_i=\begin{pmatrix}0&A_i\\-A_i&0\end{pmatrix},\quad
 \Gamma_8=\begin{pmatrix}0&I\\I&0\end{pmatrix},\quad
 \Gamma_9=\begin{pmatrix}I&0\\0&-I\end{pmatrix}.
\]
Locally in this proof let $X:=(x_{ai})_{i\le7}$, $z_a:=x_{a8}-\mathrm i x_{a9}$ and
$\lambda_{ja}:=(\theta^a_j+\mathrm i\theta^a_{j+8})/\sqrt2$ for $j\le8$. Use exterior multiplications by $dx_{ai}$ and $d\bar z_a$ to represent $\lambda_{ia}$ ($i\le7$) and $\lambda_{8a}^\dagger$, respectively. Take these one-forms orthonormal in the Fock metric. The adjoints contract. With $\mathcal Q:=(Q_8+\mathrm iQ_{16})/\sqrt2$, direct multiplication gives
\[
\begin{aligned}
 \mathcal Q&=\mathcal Q_++\mathcal Q_-,\qquad
 \mathcal Q_+=d_X-dP\wedge+2\bar\partial_z,\qquad
 P:=-\frac16 f^{abc}C_{ijk}x_{ai}x_{bj}x_{ck},\\
 \mathcal Q_-&=f^{abc}\bigl(-x_{bi}z_c\lambda_{ia}^\dagger+
               \mathrm i x_{b8}x_{c9}\lambda_{8a}\bigr).
\end{aligned}
\]
The two parts raise and lower total form degree by one. Gauge rotations preserve degree, since they rotate the three colors on each set of generators and the vacuum line carries a trivial character. Since $\mathcal Q$ is gauge invariant, its
degree-raising and degree-lowering parts separately commute with
gauge averaging. The differential identity $\mathcal Q^2=0$ on gauge singlets holds also for smooth nonnormalizable singlets by invariant cutoffs. For a form of bidegree $(p,q)$, the fermionic part of $J_{89}^{\rm rot}$ is
\[
 \frac12\left(12-\sum_{ja}\lambda_{ja}\lambda_{ja}^\dagger\right)
 =\frac12\bigl(12-(p+3-q)\bigr).
\]
Since orbital weights are integers, invariance under a $2\pi$ rotation forces $p+q$ odd.

The raising part $\mathcal Q_+$ kills the highest component. We prove odd exactness for $\mathcal Q_+$ on smooth coefficients satisfying
\[
 |\partial^\alpha f|\le C_\alpha\langle X\rangle^{N_\alpha}\langle z\rangle^M,
 \qquad \langle y\rangle:=(1+|y|^2)^{1/2},
\]
where one integer $M\ge0$ works for all derivatives. Both charge parts preserve this class, allowing larger $M$.

First eliminate the three complex directions in turn. For one coordinate $\zeta$, solve $\partial_{\bar\zeta}u=f$ with the Cauchy kernel
\[
 u(\zeta)=\frac1\pi\int_{\mathbb C}
 \left(\frac1{\zeta-w}+\mathbf1_{|w|>1}\sum_{j=0}^{M+1}
 \frac{\zeta^j}{w^{j+1}}\right)f(w)\,d^2w ,
\]
with parameters suppressed. For $|w|>2(1+|\zeta|)$ its kernel is bounded by $2|\zeta|^{M+2}|w|^{-M-3}$. On the interior disk the integral of the absolute kernel is $O((1+|\zeta|)^{M+3})$ by local integrability of the pole and the cutoff in the sum. These estimates give the common exponent $2M+4$ for all parameter derivatives. Interior estimates for $\bar\partial$ on unit disks give the same exponent for all derivatives in $\zeta$. Writing a closed form as $a+d\bar\zeta\wedge b$ with $a,b$ free of $d\bar\zeta$, subtract $\mathcal Q_+u$ with $2\partial_{\bar\zeta}u=b$. The result has no $d\bar\zeta$ and is holomorphic in $\zeta$, hence polynomial by the growth bound. Continue coefficientwise. The remaining coefficients are odd closed forms for $d_P=d_X-dP\wedge$ on $\mathbb R^{21}$.

For the remaining odd $k$-form $\omega$ we give a direct argument motivated by ref.~\cite{remotefiber}. Since $\alpha:=e^{-P}\omega$ is closed, radial homotopy with $E=X\cdot\partial_X$ and $\mu_sX=sX$ gives primitives
\[
 A=\int_0^1\mu_s^*(\iota_E\alpha)\frac{ds}{s},\qquad
 B=-\int_1^\infty\mu_s^*(\iota_E\alpha)\frac{ds}{s}\quad(P>1).
\]
For $e^PA$ on $P\le3$ and $e^PB$ on $P>1$, every differentiated integrand is bounded by a polynomial in $s,X$ times $s^{k-1}e^{(1-s^3)P}$. Thus all derivatives have polynomial growth.

On $1<P<3$ the difference $A-B$ is closed with polynomial bounds. For the three rows $u,v,w$ of $X$, $P=-\sqrt2(u\times v)\cdot w$ with the octonionic cross product. Write
\[
 u=a e,\quad v=b e+d f,\quad
 w=w_\perp-\frac{P}{\sqrt2\,ad}\,e\times f ,
 \qquad a,d>0,\quad w_\perp\perp e\times f ,
\]
where $(e,f)$ is an orthonormal pair. Here $|u\times v|^2=|u|^2|v|^2-(u\cdot v)^2$. Interpolating $(a,b,d,w_\perp,P)$ linearly to $(1,0,1,0,2)$ retracts the band onto $V_2(\mathbb R^7)$. The maps and all derivatives have uniform polynomial bounds since $ad\ge1/(\sqrt2|w|)$ and $a,d\le |X|$. This Stiefel manifold is the unit tangent sphere bundle of $S^6$. The Euler number of $TS^6$ is two, so the Gysin sequence gives reduced complex cohomology only in degree eleven. For $k>1$, $k-1$ is positive and even. A primitive on the compact retract and the homotopy formula give $A-B=dC$ on the band with all derivatives polynomially bounded. For $k=1$, $A-B$ is constant on the band. We subtract this constant
from $A$ throughout $P\le3$. Since $e^P\le e^3$ there, $e^PA$
and its derivatives remain polynomially bounded.
Choose $\chi(P)$ zero up to $3/2$ and one from $5/2$ onwards. The form $e^P(A-d(\chi C))$ on the band glues to $e^PA$ below and $e^PB$ above, omitting the correction for $k=1$. It is a polynomially bounded $d_P$-primitive with the required derivative bounds. This proves odd exactness for $\mathcal Q_+$.

Gauge-average the primitive of the highest component and subtract its $\mathcal Q$ image. The remainder stays $\mathcal Q$-closed and drops at least two degrees. Finite descent gives $\Omega=\mathcal Q\Xi$, $\Xi$ of polynomial growth. With invariant cutoffs $\chi_L=\chi(R/L)$, $\mathcal Q^\dagger\Omega=0$ gives
\[
 \langle\chi_L\Omega,\Omega\rangle=-\langle[\mathcal Q,\chi_L]\Xi,\Omega\rangle\longrightarrow0
\]
by rapid decay on the shell. Hence $\Omega=0$, proving injectivity of the tail amplitude as used in section~\ref{sec:tails}.

\section{Low-energy bounds and transverse excitations}
\label{app:transfer}
Section~\ref{sec:regions} needs bounds on localized sources and transverse
excitations at wavelength-scale separations. The first also gives the
weighted inverse bound in section~\ref{sec:wardexist}.

\subsection{Suppression of localized sources}
\label{app:lift}\label{app:weighted}
To bound the low-energy projection without assuming a bound state, set $P_0:=1_{\{0\}}(h_2)$ and $\widehat H:=h_2+P_0$. Every zero state is a singlet, so appendix~\ref{app:twobodygraph} with $\alpha=4$ gives $\|W^3P_0\|<\infty$. The unit ball in the kernel has uniformly small tails and bounded local $H^1$ norms by the product identity, positivity of $V_B$ and local boundedness of $V_F$. Rellich compactness gives finite dimension.

Suppose $\widehat H\ge c_* W^{-2}$ fails for every $c_*>0$ on singlets. Take singlets in the form domain with $\|W^{-1}u_j\|=1$ and $\mathfrak h[u_j]+\|P_0u_j\|^2\to0$. For $1/2<c<121/8$ and a smooth radial partition with exterior member $\eta_o$, IMS localization and eq.~\eqref{eq:exteriorhardy} give
\[
 c\|R^{-1}\eta_o u_j\|^2\le \mathfrak h[\eta_o u_j]\le\mathfrak h[u_j]+C\|1_{\rm collar}u_j\|^2 .
\]
Fix $A$ sufficiently large and take $\eta_o$ to vanish for $R\le A$
and to equal one for $R\ge2A$. Since $W^{-1}\le R^{-1}$, we obtain
\[
 1=\|W^{-1}u_j\|^2\le C_A\|\mathbf1_{R\le2A}u_j\|^2
     +c^{-1}\mathfrak h[u_j].
\]
Thus the norm in this fixed ball stays bounded away from zero.
Moving the collar gives local bounds on the energy form and hence
on the $H^1$ norm. A diagonal subsequence converges strongly in
local $L^2$ to $u\ne0$, weakly in local $H^1$, and weakly
in $L^2$ after multiplication by $W^{-1}$. Form Cauchy--Schwarz gives $\mathfrak h(\phi,u_j)\to0$ on compact physical tests. Gauge averaging gives $h_2u=0$ distributionally.

Testing with $a^2u$ by local smoothing gives $\mathfrak h[au]=\|u\nabla a\|^2/2$ for smooth compact invariant real $a$. Take $a=\eta w_\delta\chi_M$ with the previous exterior and outer cutoffs and $w_\delta:=R/(1+\delta R)^2$. At fixed $\delta>0$, $|Rw'_\delta|\le w_\delta=O_\delta(R^{-1})$. Applying the identity to cutoff differences gives form convergence as $M\to\infty$ since $W^{-1}u\in L^2$. Hence
\[
 (c-1/2)\|R^{-1}\eta w_\delta u\|^2\le C\|1_{\rm collar}u\|^2.
\]
Monotone convergence as $\delta\downarrow0$ gives $u\in L^2$. Now $\mathfrak h[\chi_Mu]\le CM^{-2}\|u\|^2$ puts $u$ in the kernel by closedness. But every kernel vector $b$ satisfies
\[
 \langle b,u\rangle=\lim_j\langle Wb,W^{-1}u_j\rangle=\lim_j\langle b,P_0u_j\rangle=0.
\]
This contradiction proves the weighted bound. It also holds on the $\mathbf{44}$ by eq.~\eqref{eq:apphardy44}.

For $\epsilon>0$ set $\mathcal R_\epsilon:=(\widehat H+\epsilon)^{-1}$ and $u=\mathcal R_\epsilon d$. The variational principle gives
\[
 c_*\|W^{-1}u\|^2+\epsilon\|u\|^2\le\|\mathcal R_\epsilon^{1/2}d\|^2\le c_*^{-1}\|Wd\|^2.
\]
Use $(h_2+\epsilon)u=d'$ with $d':=d-P_0d/(1+\epsilon)$, so $\|W^3d'\|\le C\|W^3d\|$ without commuting $W$ with $P_0$. For $g:=\eta R^2(1+R/L)^{-2}\chi_M$, form approximation gives
\[
 \mathfrak h[gu]+\epsilon\|gu\|^2=\Re\langle g^2u,d'\rangle+\frac12\|u\nabla g\|^2 .
\]
The source term is bounded by $\|R^{-1}gu\|\|W^3d'\|$. The outer cross term is nonpositive, so the gradient term is at most
\[
 2\|R^{-1}gu\|^2+C\|W^{-1}u\|^2+CL^4M^{-2}\|u\|^2.
\]
Use the exterior bound with $c>2$ and Young's inequality. Send $M\to\infty$ at fixed $L,\epsilon$, then $L\to\infty$. The initial bound controls the interior. Applying the estimate for $\mathcal R_\epsilon^{1/2}$ to $u$ now gives
\[
 \|\mathcal R_\epsilon^{3/2}d\|=\|\mathcal R_\epsilon^{1/2}u\|
 \le c_*^{-1/2}\|Wu\|\le C\|W^3d\|.
\]

Interpolate $\mathcal R_\epsilon^{3z/2}W^{-3z}$ in matrix elements on $0\le\Re z\le1$ using unitarity of the imaginary powers on both boundaries. Uniformly for $\epsilon>0$,
\[
 \|\mathcal R_\epsilon^{p/2}d\|\le C^{p/3}\|W^pd\|,\qquad 0\le p\le3 .
\]
This proves eq.~\eqref{eq:bandbound} and provides the $p=2$ estimate used before projection off the kernel in section~\ref{sec:ward}.

\subsection{Transverse excitations on an annulus}
\label{app:annularcorrection}
In flat measure before cutoff, eq.~\eqref{eq:valleyfull} reads
\[
 \mathcal T^*h_2\mathcal T=F+B_Y-\frac12 D^2+V_{\rm eff}+\mathcal E,\qquad
 V_{\rm eff}:=-4/r^2+\Sigma^*\Sigma/(2r^2)+\det W_f.
\]
Since $B_YJ_0$ has energy $2\omega$, set $S_1:=-B_YJ_0/(2\omega)$. Then $FS_1=-B_YJ_0$. Subtracting $J_0h_0$ leaves at the next order
\[
 Z_d:=-\sum_i(D_iJ_0)\partial_i-\frac12(D^2J_0)+V_{\rm eff}J_0+B_YS_1.
\]
By $J_0^*D_iJ_0=0$ and the six-term cancellation in appendix~\ref{app:fastgap}, $J_0^*Z_d=0$ on all polarizations. The range of $Z_d$ thus lies in the excited subspace,
where we can invert $F$. Taking $S_2:=-F^+Z_d$ gives $FS_2=-Z_d$. Both corrections preserve reflection. Apply cutoffs last,
\[
 J_2:=\mathcal T\chi_{\rm out}\chi_c(J_0+S_1+S_2).
\]

On $U_k f$ in eq.~\eqref{eq:annularcorrection}, $r\asymp k^{-1}$. In the scaled coordinate $\sqrt r\,w$, the finitely many oscillator states are polynomials times a fixed Gaussian. Thus $w$ costs $O(k^{1/2})$, $F^+$ and each horizontal or profile derivative $O(k)$, giving $S_1,S_2$ of orders $k^{3/2},k^3$.
On these columns the coefficients of $\mathcal E$ on the cone, namely $E_j$, $A_g-r^{-2}I$, $G_{\rm sl}-I$ and $E_g$, have fast norms of orders $k^5,k^5,k^3,k^{5/2}$, respectively, by the bound on $E_j$ and $S_{\rm sl}-I=r^{-2}S_{\rm sl}W_f$. The last two carry two and one derivatives, including those on coefficients since $D_iW_f=0$ and $D_iw_{ja}=-n_jw_{ia}/r$. Thus $\mathcal E$, $B_YS_2$ and the remaining kinetic and potential terms on the corrections, including $-(S_1+S_2)h_0$, are $O_f(k^{7/2})$. The inner cutoff is one for small $k$. Gaussian decay suppresses cone cutoff and normalization errors beyond every power. The smooth compact physical vector $J_2U_kf$ belongs to $D(h_2)$, proving eq.~\eqref{eq:annularcorrection}.

\section{From the long-range interaction to the boundary flux}
\label{app:norm}

To fix the magnitude of the tail by a boundary flux, we compare
the $r^{-9}$ terms produced by $H$ and $C_{ij}$ on the same growing
test.

We first reduce the Hamiltonian and all sixteen supercharges
together, determine the quartic long-range interaction, and then
derive the local two-form in eq.~\eqref{eq:wardKlocal}. None of these
steps assumes the existence of a zero-energy bound state. The weighted
estimates at the end of this appendix connect the local result to the
existence argument and the boundary flux in sections~\ref{sec:wardexist}
and~\ref{sec:wardflux}.
The $\mathbf{36}$ of ref.~\cite{sanjurjozikopoulos}, studied there as
a scattering channel, enters here through the physical operator
$C_{ij}$ of eq.~\eqref{eq:wardproduct}.

We use the relative Hamiltonian $H=h_2$ of eq.~\eqref{eq:canonical}
at zero energy and the conventions of appendix~\ref{app:threshold},
counting spatial and color indices from zero in this appendix.
Here $i=0,\ldots,8$ and $a=0,1,2$ correspond to $i+1$ and $a+1$
in the main text. In particular, the pole $e_0$ is the first spatial
axis and color 2 is the third color. Thus
$\gamma^i=\Gamma_{i+1}$, $\theta:=\theta^2=\zeta$ is neutral,
$\{\theta^a_\alpha,\theta^b_\beta\}=\delta_{ab}\delta_{\alpha\beta}$
and $f^{abc}=\nu\epsilon_{abc}$ with $\nu=\sqrt2$.
Equation~\eqref{eq:charges} reads
\[
 Q_\alpha=(\gamma^i\theta^a)_\alpha p_{ai}
 +\frac12 f^{abc} x_{bi}x_{cj}(\gamma^{ij}\theta^a)_\alpha,
 \qquad p_{ai}=-\mathrm i\partial_{x_{ai}},\qquad
 \gamma^{ij}=\frac12[\gamma^i,\gamma^j].
\]

In the chart of appendix~\ref{app:valleyform} take $y=rn$ with largest singular
value $r$, and put $z=\sqrt r\,w$ for the two transverse eight-vectors.
Counting the orbit and orientation cover once gives the isometric
measure $r^8dr\,dn\,dz$. Let $J$ insert the dilated vacuum $J_0$
of appendix~\ref{app:fastgap} (Gaussian and filled determinant).
By appendix~\ref{app:radialbmn} the only angular singlet in this
space is $JY$, with the unit-normalized degree-two harmonic
$Y$ of section~\ref{sec:su2}.

\subsection{Common reduction of the Hamiltonian and the supercharges}
\label{sec:kmpair}
To retain intermediate states we reduce $H$ and all sixteen charges
together. Write $\omega=\nu r$ and $L_{ij}=-\mathrm i(y_i\partial_j-y_j\partial_i)$.
At fixed $z$, let degree count the change in homogeneity in $y$.
Then $r\partial_y$ has degree zero. For large~$r$,
\[
 H\sim\sum_{n\ge0}H_n,\quad Q_\alpha\sim\sum_{n\ge0}Q_{\alpha n},
 \qquad \deg H_n=1-3n/2,\quad\deg Q_{\alpha n}=1/2-3n/2.
\]
Each term preserves polynomial Gaussians with smooth angular
coefficients. After dilation the oscillator $F$ of appendix~\ref{app:fastgap}
becomes $H_0$. Write $F_1:=H_0/r$ so that its level spacing is $\nu$.
The kernel projection of $H_0$ is $\Pi=JJ^*$ and its reduced inverse
is $r^{-1}F_1^+$. Before imposing cutoffs, Taylor remainders of order
$N+1$ in $w/r$ on a narrow fixed cone are $O(r^{-3(N+1)/2})$
times polynomial weights in $z$, also after finitely many
$r\partial_y,\partial_z$ derivatives. Gaussian decay controls cutoff
derivatives, giving the corresponding fast-norm bounds for any
fixed finite product by expansion of its factors.

Use $M,S_{\rm sl},C_{\rm sl}$ of appendix~\ref{app:valleyform},
with $w$ in columns and $\Sigma_a:=\mathrm i(\theta^a)^T\theta$.
The physical column carries $r^4/\sqrt{2\pi\det M}$
(section~\ref{sec:su2}). Keep the neutral spinor basis Cartesian and use
exterior (Weyl) order. Give
$p=-\mathrm i\partial_y$ weight two, $\theta$ one and charged
operators zero. Then
\[
 w_*:=2\deg_p+\deg_\theta,\qquad
 w_*(H_n)\le n,\qquad w_*(Q_{\alpha n})\le n,
\]
except for $p^2/2$ in $H_2$ and $(\gamma\cdot p\,\theta)_\alpha$
in $Q_{\alpha1}$.
Indeed the linear Yukawa coupling contains one neutral fermion at
index one. The transverse quartic and density terms start at two.
The angular coefficients $G_{\rm sl}-I$, $E_g$ and $A_g$ in
appendix~\ref{app:valleyform} start at indices four, three and two.
Frame and dilation connections have weight zero.
In $Q$ the fast derivative is charged. Applying $M^{-T}$ to
$(-\Sigma,L_\perp)$ gives the charged row
$r^{-1}S_{\rm sl}(w^TL_\perp-\Sigma)$ at indices two and one,
and the neutral row
$L_\perp+C_{\rm sl}L_\perp-r^{-2}wS_{\rm sl}\Sigma$
starting at one, three and two. The last term including its neutral Majorana
has weight at most two. Each further $w^Tw/r^2$ raises the index by two.
The $rw$ and $ww$ potentials carry a charged and a neutral generator,
respectively. Density derivatives only lower momentum degree.

At each index $n>0$ replace $H$ by $e^{-S_n}H e^{S_n}$.
The skew generator $S_n$ has only off-diagonal blocks, $X$ below
and $-X^*$ above.
For $D=(1-\Pi)H_n^{\rm current}\Pi$ take
\[
 X=-r^{-1}F_1^+D,\qquad D+[H_0,S_n]_{\perp,0}=D+rF_1 X=0 .
\]
This differential identity uses $H_0\Pi=0$ on the right.
For polynomial degree at most $d$ the fast spectrum of $F_1$ lies in
$\nu\{0,\ldots,d+16\}$, so $F_1^+$ is polynomial there.
On compact slow tests with flat fast measure the dilation term
$n_i(4+z\cdot\partial_z/2)/r$ is skew. Adjoints include the tangent
divergence and all compositions differentiate the moving $J,\Pi$.
In particular $(1-\Pi)p^2\Pi$ loses its second-order symbol.

Inductively $S_n$ and the index-$n$ coefficient of the isometric
ground column $\mathcal W$ starting with $J$ have degree $-3n/2$
and weight at most $n$. Products add weight bounds. In commutators
with either exceptional term the highest symbols cancel since the
exceptional symbols are scalars on fast variables. The graded product
rule ensures this even for odd charged coefficients.
A momentum derivative or neutral contraction then costs two units.
Exponentials truncate at fixed index, requiring no global unitary.
The construction respects frame changes, Spin(9) and residual gauge
symmetry including reflection.

Carry this construction through index nine. The growing test needs
terms through eight and a bound at nine. On physical sections
$[Q_\alpha,H]=0$ forces $rF_1$ to annihilate the first possible
lower block of the transformed charge. Invertibility on the complement
and adjointness eliminate both blocks. Thus through eight the intermediate term
$J^*\widetilde Q_\alpha(1-\Pi)\widetilde Q_\beta J$ vanishes for the
transformed charges. The ground operators satisfy
$\{q_\alpha,q_\beta\}=2\delta_{\alpha\beta}h$ for every pair.
Reflection extends arbitrary compact tests on a patch disjoint from
its antipode, so the identities hold locally on all 256 components.

The charged fermion parities of $H_n,Q_{\alpha n}$ are $n,n+1$
modulo two, leaving only even indices in $h$ and odd in $q_\alpha$.
Writing $h^{(n)}$ for index $n$, we obtain
\[
 h^{(2)}=h_0=p^2/2,\qquad q_{\alpha1}=q^0_\alpha=(\gamma\cdot p\,\theta)_\alpha .
\]
The leading fast charge kills the vacuum, so its commutator contributes
nothing there. In units of $-\mathrm i(n\cdot\gamma\,\theta)_\alpha/r$
the charged covariance, Gaussian Euler derivative and density give
$1-4+3=0$. The quadratic mean vanishes by antisymmetry and the
real determinant has zero connection. Ordinary angular differentiation
survives, giving $(q^0_\alpha)^2=h^{(2)}$ without summation, as in
the inverse-square cancellation of appendix~\ref{app:fastgap}.
Equivariance on the sphere makes each contracted coefficient a matrix
element of a finite tensor representation with finite harmonic expansion.

\subsection{Supersymmetry constraints on the effective interaction}
\label{sec:wardconstraints}
A change of ground basis contributes a commutator with $h_0$, hence
a Fourier factor $p\cdot\xi$. At $n=4,6,8$, after removing lower
corrections, put $h'=h^{(n)}$, $q'_\alpha=q_{\alpha,n-1}$.
The free symbols are quadratic, so the first contraction gives the
exact super-Weyl commutation equation
\begin{equation}
 D_\alpha \widehat h'=t\,\widehat q'_\alpha,\qquad
 D_\alpha=(\gamma\cdot p)_{\alpha b}\partial^L_{\theta_b}
              +(\gamma\cdot \xi\,\theta)_\alpha,\quad
 t=p\cdot\xi .
 \label{eq:kmd}
\end{equation}
Our Fourier phase is $-\mathrm i y\cdot\xi$ with no prefactor,
so $\widehat{r^{-7}}=7S_8/\xi^2$. The identities hold off $y=0$,
hence modulo contact terms, polynomials in $\xi$.

Put $s=\xi^2$, $R=\mathbb C[p,\xi]$ and $R_s=R[s^{-1}]$.
The coefficient module of the Fourier transforms, modulo contacts,
is contained in
\[
 \mathcal M=(R_s/R)\oplus s^{-1/2}R_s\oplus R\log s .
\]
For a spherical harmonic $Y_l$ write the radial factor $|y|^{-b-l}$
multiplying its harmonic polynomial as a Gaussian integral.
Continuation in $b$ gives
\[
 \widehat{|y|^{-b}Y_l(y/|y|)}
 =(-\mathrm i)^l2^{9-b}\pi^{9/2}
 \frac{\Gamma((9+l-b)/2)}{\Gamma((l+b)/2)}
 |\xi|^{b-9}Y_l(\xi/|\xi|).
\]
At poles $b=9+l+2j$ the finite part leaves a polynomial times $\log s$.
We invert only terms of $\xi$ degree at least $-7$. Even the logarithmic
terms give smooth homogeneous functions off $y=0$ with finite angular
expansions.
Start on $\xi\ne0$. Distributions supported at $\xi=0$ would
represent polynomials in $y$ and must be retained. At momentum degree
$d$, the Fourier degrees of $h',q'_\alpha$ and a generator with
$\widehat h'=t\widehat T_{\rm u}$ are
$3n/2-10-d,3n/2-11-d,3n/2-12-d$.
Since $d$ is bounded by $n/2,n/2-1,n/2-1$, these are at least
$n-10,n-10,n-11$, all above $-9$. Only these locally integrable
degrees occur in inversion, excluding support at zero of degree $-9-j$.

As $s,t$ are coprime, $t$ acts injectively on $\mathcal M$.
Modulo $t$ replace $R$ by the domain $A=R/(t)$.
Here $p^2$ and each $\xi_i$ act injectively even on $A_s/A$.
Indeed $A/(s)$ is a domain. Away from $\xi=0$, $s=t=0$ is a
vector bundle over the punctured null cone. The omitted locus has
lower dimension and this generically reduced complete intersection
has no embedded components. Thus $p^2,\xi_i$ are nonzero divisors
modulo $s$, hence successively modulo each power of $s$.

At fixed weight in this quotient contract \eqref{eq:kmd} with
$\theta^T(\gamma\cdot p)$. The Euler operator in neutral degree $j$
gives, with $B=\theta^T(\gamma\cdot p)(\gamma\cdot\xi)\theta$,
\begin{equation}
 (j+2)p^2 \widehat h'_{j+2}=-B\widehat h'_j .
 \label{eq:kmeuler}
\end{equation}
Thus the scalar determines every component. Rotation averaging
leaves only $p^2,t,s$. Modulo $t$ the scalar at momentum degree $m$
vanishes for odd $m$ and otherwise equals $(p^2)^{m/2}$ times a
coefficient of $\xi$ degree $3n/2-10-m$. At weight zero
\eqref{eq:kmd} requires $(\gamma\cdot\xi)\theta\,\widehat h'_0=0$,
excluding a momentum-independent term.

At weight four the coefficient $a$ of $p^2$ is proportional to
$s^{-3},s^{-3/2},\log s$ for $n=4,6,8$ respectively.
By \eqref{eq:kmeuler}, $8p^2\widehat h'_4=a B^2$.
For $n=4$ injectivity modulo $s$ bounds the pole by three.
Clear $s^3$ and reduce modulo $s$. For $n=6$ first factor out
$s^{-1/2}$ and clear the remaining pole likewise. For $n=8$
compare logarithmic coefficients. Nonzero $a$ would force $B^2$
to vanish on orthogonal null pairs. But for $p=e_0+\mathrm i e_1$,
$\xi=e_2+\mathrm i e_3$ the skew matrix
$(\gamma\cdot p)(\gamma\cdot\xi)$ is proportional to a product
of two distinct annihilators in the four-mode spin module.
Its rank is four, so its exterior square is nonzero.

Only weight eight at $n=8$ remains, with scalar proportional to
$(p^2)^2/s$, or $c(p^2)^2/r^7$ in position space.
At fixed $c$, the difference $\Delta\widehat h'$ (current minus
target) thus vanishes modulo $t$. For a component $P/s^m$ in
$R_s/R$, its image in $A_s$ then lies in $A$. Since $A$ embeds
in $A_s$, clearing denominators gives $P-s^mF=tG$ with $F,G\in R$.
In the other two summands, remove the factor $s^{-1/2}$ or $\log s$
and clear any powers of $s$ in the denominator. The numerator
itself is then divisible by $t$. We obtain
\[
 \Delta\widehat h'=t\widehat T_{\rm u},\qquad
 \Delta\widehat q'_\alpha=D_\alpha\widehat T_{\rm u}
\]
where the second identity follows from \eqref{eq:kmd} and
injectivity of $t$. The component $P/s^m$, for example, contributes
$G/s^m$ to $\widehat T_{\rm u}$. No factor $1/t$ remains. Each
component is polynomial in $p$, so Fourier inversion in $\xi$ gives
a local differential operator on $y\ne0$. The two differences are
the Fourier transforms of
$[h_0,T_{\rm u}]$ and $[q^0_\alpha,T_{\rm u}]$.
The bidegrees of $t$ give a homogeneous
equivariant generator of slow degree $-3(n-2)/2$ and weight at
most $n-2$. Hermiticity allows its skew part and averaging retains
reflection. Thus $\mathcal W\mapsto\mathcal W\exp(-T_{\rm u})$
removes both differences by one formal unitary at each step,
including lower weights from quantum ordering.

The weight $w_*/2$ agrees with the derivative order of
ref.~\cite{km4} for leading symbols with one velocity per momentum
and no differentiated spinors. The index $n$ also counts inverse
powers of separation. A common conjugation, as in the operator
approach of ref.~\cite{pss}, preserves the algebra. A general
field redefinition of an effective action need not have such a
unitary implementation.

For the homogeneous differential operators on $y\ne0$ used here,
the quartic term survives such conjugations. Let $g_{\rm cub}$ be the scalar
cubic Weyl symbol of $T_{\rm u}$ at $n=8$. Along $y=b+\tau P$ the
scalar quartic symbol of $[h_0,T_{\rm u}]$ is
$-\mathrm i\,\mathrm d g_{\rm cub}(y,P)/\mathrm d\tau$. Its integral vanishes
since $g_{\rm cub}=O(r^{-6})$. For $b\cdot P=0$ and $b,P\ne0$ the integral
of $(P^2)^2/r^7$ equals $16|P|^3/(15|b|^6)$.

We compare the uncontracted Ward equations above with the contraction
in the operator argument of Paban, Sethi and Stern (PSS)~\cite{pss}.
Their nonrenormalization theorem for the effective action is a
separate result. For this comparison only, put
$P=\gamma\cdot p$, $X=\gamma\cdot\xi$, $K=PX-tI$ and $\widehat f=7S_8c/s$.
Before taking the quotient by $t$, represent degrees zero, two and four
of $\widehat h'$ by $\widehat f[(p^2)^2-p^2B/2+B^2/8]$. For
$\psi=\sqrt2\,\theta$ and $Q_{\rm PSS}=\sqrt2\,q$, eq.~\eqref{eq:kmd}
gives the corrections to the coefficients of $(\gamma^i\psi)_b$ and
$\psi_c\psi_k\psi_l$ in the $b$th charge,
\[
 \delta\widehat D_i=\widehat f p^2p_i,\qquad
 \widehat f_{bckl}=-\frac14\widehat f P_{b[c}K_{kl]} .
\]
The three-fermion coefficient includes the adjoint and the brackets
denote normalized antisymmetrization. Contracting their eq.~(3.12) with any
symmetric traceless spinor matrix $\Gamma$ gives
\[
 \widehat f p^2(X\Gamma P-P\Gamma X)
 +\widehat f\{P\Gamma P,K\}=0 ,
\]
since $PK=-KP=p^2X-tP$.

The contraction in eq.~(3.17) of ref.~\cite{pss} differs from
the vector projection of the tensors in (3.15). Put $u=p^2\xi-tp$, $\ell_{ijv}=\delta_{iv}u_j-\delta_{jv}u_i$
and $T_{ijv}=(p_i\xi_j-p_j\xi_i)p_v$. For a rank-three or
rank-four gamma matrix $\Gamma$, contraction gives
\[
 \sum_{bc}\Gamma_{bc}\widehat f_{bckl}
 =\frac{1}{12}\widehat f (P\Gamma K+K\Gamma^T P)_{kl}.
\]
Expanding in this orthogonal basis gives the last two coefficients
in (3.15) after antisymmetrization,
\[
 c_{ijv}=\frac{\widehat f}{384}(\ell_{ijv}-4T_{ijv}),\qquad
 d_{ijv}=\frac{\widehat f}{1152}(\ell_{ijv}-6T_{ijv}).
\]
For rank-four $\Gamma$, the contraction in (3.17) annihilates $T$.
Indeed, for $p$ along axis zero, neither the
rank-three part of $P\Gamma$ nor the dual of its rank-five part
carries index zero. Yet $\sum_i T_{iji}=u_j$, so the vector part
of $T$ is $\ell/8$. The coefficients of $\ell$ that survive in
(3.17) have ratio $1/3$ ($d$ to $c$), whereas the vector
projections before contraction have ratio $1/6$. The traceless
part of $T$ contributes to the cancellation. The contracted ratio is thus
compatible with these tensor coefficients of the quartic interaction.

\subsection{The quartic interaction from transverse motion}
\label{sec:wardtransport}
To determine $c$ directly from $H$, put $y=L\tilde y$, $w=L^{-1/2}z$
in $H\mathcal W=\mathcal W h$ and conjugate by
$\exp(\mathrm iL^3P\cdot \tilde y)$. Here $\tilde y$ denotes the rescaled coordinate.
Subtract $L^4P^2/2$ on both sides before dividing by $L$.
Taking $k$ phase factors from $p_y=L^{-1}(p_{\tilde y}+L^3P)$ at index $n$
gives $L^{3k-3n/2}$, also for $\mathcal W_n$. Except for the free
kinetic term, $2k\le2\deg_p\le n-\deg_\theta$. Hence no positive power
remains and only $2k=n$, $\deg_p=k$, $\deg_\theta=0$ contribute
at $L^0$. For $k\le4$ and $n\ge9$ the exponent is at most $-3/2$.
We take the limit coefficient by coefficient through degree four
in $P$. On compact annuli in $\tilde y$ the Taylor bounds of
appendix~\ref{sec:kmpair} apply to these finite products.
No convergence of the full series at fixed $P$ is assumed.

The free cross term gives transport. For a slow test function $f$,
the term $S P\cdot\partial_{\tilde y} f$ in $P\cdot D_{\tilde y}(Sf)$ cancels
against the same term on the right. Thus the column $S$ and
the scalar $E$ satisfy
\[
 \begin{aligned}
 (F_{\tilde y}+U_2-\mathrm iP\cdot D_{\tilde y})S&=SE,\qquad
 U_2=\frac{3}{2r^2}\sum_{a=0}^1(P_\perp\cdot z_a)^2 ,\\
 F_{\tilde y}&=\frac12(-\Delta_z+\omega^2 |z|^2)
 +\omega\psi_{\rm ch}^\dagger(n\cdot\gamma)\psi_{\rm ch}.
 \end{aligned}
\]
Here $r=|\tilde y|$, $n=\tilde y/r$, $\omega=\nu r$, $P_\perp=(I-nn^T)P$ and
$\psi_{\rm ch}=(\theta^0+\mathrm i\theta^1)/\sqrt2$.
Only $3C_{\rm sl}$ contributes to $U_2$. Higher powers, $\Sigma$ terms,
the quartic potential and density correction have negative $L$ degree.

The isometry $g\mapsto r^4g(\sqrt r\,z)$ from the original
$\sqrt{|y|}\,w$ removes the dilation connection, leaving the
horizontal derivative $D_{\tilde y}$ at fixed $z$. With unit vacuum component
of $S$, projection determines each successive energy coefficient
and the reduced fast inverse fixes the complement.
Replacing $S$ by $Ss$ with $s=1+O(P)$ shifts $E$ by
$-\mathrm iP\cdot\partial_{\tilde y}\log s$. At degrees $j=1,2,3$ in $P$,
$\log s$ has homogeneity $-2j$ in $\tilde y$. Its derivative is locally
integrable and transforms to a multiple of $P\cdot\xi$, leaving
the class invariant. Leading Gaussian normalization adds only a
first-degree total derivative.

Use a parallel tangent frame along $\tilde y=b+tP$. Write
$a=\dot r/r$, $u_\perp=|P_\perp|/r$. Then
$\dot a=u_\perp^2-a^2$ and $\dot u_\perp=-2au_\perp$. There are seven pairs of real
oscillators with frequency squared $\omega^2$ and one pair with
frequency squared $\omega^2+3u_\perp^2$. Each pair with shift $K$ gives
the scalar energy $A$ of an unnormalized Gaussian with
$\mathrm i\dot A=A^2-\omega^2-K$. Its coefficients in increasing
velocity degree obey
\[
 A_0=\omega,\qquad A_1=\frac{\mathrm ia}{2},\qquad
 A_2=\frac{3a^2-2u_\perp^2+4K}{8\omega},\qquad
 A_4\equiv-\frac{A_2^2}{2\omega},
\]
where $\equiv$ discards total derivatives, here
$(\mathrm i/2)(d/dt)(A_3/\omega)$.

In the plane of motion $\gamma\cdot n$ is rotated with angular
speed $u_\perp$. The spin lift gives eight identical two-level systems
with diagonal entries $-\omega,\omega$ and off-diagonal
$k=u_\perp/2$ after a constant phase choice. The lower level in each
is occupied. For the ratio $Z$ of upper to lower amplitudes,
$\mathrm i\dot Z=k+2\omega Z-kZ^2$. The scalar energy per system
is $-\omega+kZ$, with
\[
 Z_1=-\frac{u_\perp}{4\omega},\qquad Z_2=\frac{\mathrm i\dot Z_1}{2\omega},
 \qquad kZ_3\equiv \frac{k^2Z_1^2-\dot Z_1^2}{2\omega}.
\]

In particular,
\[
 A_3=\frac{\mathrm i}{2}\frac{\mathrm d}{\mathrm dt}\frac{A_2}{\omega},
 \qquad kZ_2=-\frac{\mathrm i}{2}\frac{\mathrm d}{\mathrm dt}Z_1^2 .
\]
The derivative omitted from $kZ_3$ is $(d/dt)(Z_1\dot Z_1/(2\omega))$.
The frame calculations extend to $P_\perp=0$ by polynomiality.
In particular the anisotropic oscillator shift is the matrix
$3P_\perp P_\perp^T/r^2$, and the moving occupied space has the
analytic projectors $(1\mp n\cdot\gamma)/2$. All scalar derivative
terms beyond leading order are derivatives of homogeneous
polynomials in $P$ with smooth angular coefficients.

The sum at degree two is $-(3/2)(d/dt)(a/\omega)$.
At degree four, use $K=0$ for seven pairs, $K=3u_\perp^2$ for one,
and $\dot Z_1=3au_\perp/(4\omega)$. The sum of the $A_4$ terms
and the contribution $8kZ_3$ are, respectively, modulo total derivatives,
\[
 -\frac{7(3a^2-2u_\perp^2)^2+(3a^2+10u_\perp^2)^2}{128\omega^3},
 \qquad \frac{u_\perp^4-36a^2u_\perp^2}{16\omega^3}.
\]
Adding them and using $a^2+u_\perp^2=P^2/r^2$ gives
\[
 \frac{-9a^4-33a^2u_\perp^2-15u_\perp^4}{16\omega^3}
 =-\frac{15(P^2)^2}{16\nu^3r^7}
   -\frac1{16}\frac{\mathrm d}{\mathrm dt}\frac{a^3}{\omega^3},
\]
which proves eq.~\eqref{eq:wardtransport}.

For comparison, the decaying part of the Euclidean one-loop
interaction has coefficient $-15/16$ per pair
\cite{kmloop,km4}. At first order in this interaction the
Legendre transform gives minus the real-time Lagrangian correction
at the free velocity. This sign cancels the Wick rotation sign
for the quartic term. The separation $\nu y$ then supplies
$\nu^4/\nu^7$, in agreement with the value of $c$ just derived.

\subsection{The two-form on the full transverse space}
\label{sec:sevenjetbridge}

To retain intermediate transverse excitations we multiply the charges
before taking the ground column. In the common frame the first corrections
are $h'=h^{(8)}$ and $\delta q_\alpha=q_{\alpha7}$. Block diagonality
through index eight gives, on the full transverse space,
\[
 H\mathcal W=\mathcal W h,\qquad Q_\beta Q_\alpha\mathcal W=\mathcal W q_\beta q_\alpha .
\]
These identities hold through the retained index. The terms
$H_i\mathcal W_\ell$ and $Q_{\beta i}Q_{\alpha j}\mathcal W_\ell$
have indices $i+\ell$ and $i+j+\ell$, respectively, with
$i,j,\ell\ge0$. Since each generator in the exponentials has
positive index, only finitely many products enter at each index.

For the free charges, the Clifford relations give
\[
 (\gamma\cdot p)\gamma^{ij}(\gamma\cdot p)
 =p^2\gamma^{ij}-2p_i p_k\gamma^{kj}-2p_j p_k\gamma^{ik}.
\]
With $S_{ij}:=-\mathrm i\theta^T\gamma^{ij}\theta/4$ this yields
\[
 C^0_{ij}=-4\mathrm i(S_{ij}\Delta-2\partial_i\partial_k S_{kj}
                          -2\partial_j\partial_k S_{ik}).
\]
On singlets $S_{ij}f=-L_{ij}f$. Since
$\partial_i\partial_k L_{kj}+\partial_j\partial_k L_{ik}=L_{ij}\Delta$
in this order, $C^0_{ij}f=8\mathrm i L_{ij}h_0f$. For angular
momentum two, $h_0(r^bY)=[18-b(b+7)]r^{b-2}Y/2$.

With $\phi_0:=r^2Y$, take the finite columns
$Z:=\mathcal W_{\le8}\phi_0$ and $T:=\mathcal W_{\le2}(r^{-7}Y)$.
Use smooth
cutoffs removing the interior and restricting $|w|/r<\delta<1$,
equal to one far out near $w=0$, with $\delta$ sufficiently small.
The gap between the two largest squared singular values is at least
$(1-\delta^2)r^2$, so equivariance gives smooth physical extensions by zero.
Both $H$ and $Q_\beta Q_\alpha$ start at degree one.
The first omitted powers for $Z$ and $T$ are therefore
$2+1-27/2=-21/2$ and $-7+1-9/2=-21/2$, respectively.
To bound the remainders in norm, return to $z=\sqrt r\,w$.
On the cone the differentiated Taylor remainders of
appendix~\ref{sec:kmpair} cost at most polynomial factors in $z$
at the indicated powers of $r$. Each column coefficient is a
polynomial times a Gaussian in $z$, so multiplication by these
factors preserves square integrability. On the cone cutoff transition,
$|z|$ is of order $r^{3/2}$ and the Gaussian gives exponential decay.
Thus in fast norm, also with fixed polynomial fast weights and any
fixed finite number of fast, angular and Euler derivatives, we have
\begin{align}
 d=H_{\rm diff} Z&=Jr^{-9}d_0Y+O_f(r^{-21/2}),&
 C_{ij}Z&=Jr^{-9}U_{ij}+O_f(r^{-21/2}),\nonumber\\
 HT&=9Jr^{-9}Y+O_f(r^{-21/2}),&
 C_{ij}T&=72\mathrm i Jr^{-9} L_{ij}Y+O_f(r^{-21/2}).
 \label{eq:fourcolumns}
\end{align}

Here $h_0\phi_0=C^0_{ij}\phi_0=0$ leaves only $J$ multiplying
the leading terms, with $h'\phi_0=r^{-9}d_0Y$ by symmetry and
$h_0(r^{-7}Y)=9r^{-9}Y$. Each $W^5$-weighted remainder has
squared radial density $O(r^{8+10-21})=O(r^{-3})$. Thus $W^2d\in L^2$ despite
the growth of $Z$. Cutting off $T$ at infinity gives form convergence
since a charge costs at most $r^{1/2}$, with squared radial density
$O(r^{8-14+1})$. Distributional $HT\in L^2$ then gives $T\in D(H)$
by the physical form core.

Set $V_\alpha:=q^0_\alpha\phi_0$ and
$A_{\beta\alpha}:=q^0_\beta\delta q_\alpha\phi_0+\delta q_\beta V_\alpha$.
Before any auxiliary change of representative, the sum of the sixteen
charge squares in \eqref{eq:fourcolumns} gives the subtraction factor $8/16$,
\begin{equation}
 \mathcal K_{ij}
  =[r^{-9}]\left(\gamma^{ij}_{\beta\alpha} A_{\beta\alpha}
      -\frac{\mathrm i}{2} L_{ij}\sum_\alpha A_{\alpha\alpha}\right).
 \label{eq:sevenjetfunctional}
\end{equation}

Only the second term of $A_{\beta\alpha}$ contributes. To see why,
put $A_\alpha(y):=(\gamma\cdot y\,\theta)_\alpha$ and
$R_{ij}:=\theta^T\gamma^{ij}\theta/4$. At the pole the odd vector-spinor
is the kernel of Clifford contraction on
$(\mathbf1+\mathbf8_v)\otimes(\mathbf8_s+\mathbf8_c)$.
It contains one $\mathbf8_s$ and one $\mathbf8_c$ by
$\mathbf8_v\otimes\mathbf8_s=\mathbf8_c+\mathbf{56}_c$ and its
$s,c$ interchange. The two maps $A_\alpha Y$ and
$(\gamma\cdot n)_{\alpha\beta}A_\beta Y$ have opposite orbital
parities and are nonzero since $\sum_\alpha A_\alpha^2=8r^2$.
Residual color reflection reverses every neutral Majorana, hence acts
by fermion parity up to a scalar fixed by the allowed even $JY$.
For a charge acting on an even singlet this selects just one map
at fixed homogeneity, the one with odd orbital parity.

For any $b$, the singlet law
$(y_i\partial_j-y_j\partial_i)Y=-R_{ij}Y$ gives
\begin{align*}
 \sum_\alpha A_\alpha q^0_\alpha(r^bY)
 &=-\mathrm i (8y\cdot\partial+4y_iR_{ij}\partial_j)(r^bY)
   =-8\mathrm i(b+9)r^bY ,
\end{align*}
since $-\sum_{i<j}R_{ij}^2Y=18Y$.  The one-dimensionality just
proved yields
\[
 q^0_\alpha(r^bY)=-\mathrm i(b+9)r^{b-2}A_\alpha Y,\qquad
 r^{-9}V_\alpha=\frac{11}{2}q^0_\alpha(r^{-7}Y).
\]
Thus $\delta q_\alpha\phi_0$, of degree $-8$, is proportional to
$q^0_\alpha(r^{-7}Y)$. The free singlet identity cancels its
contribution in \eqref{eq:sevenjetfunctional}.

\subsection{Spin dependence at null momentum transfer}
\label{sec:ward44}
In the common frame $h',\delta q_\alpha$ have slow degrees $-11,-10$
and orders at most four and three. Equation~\eqref{eq:bodywardcomm}
will give the remaining matrix element from $h'$ on the $\mathbf{44}$.
Write $a:=p^2$, $k:=p-\xi/2$ for the squared mean momentum and
the incoming momentum. Modulo contacts and $t=p\cdot\xi$, the scalar
$\widehat h'_0=7S_8 c a^2/s$ is killed by $s=\xi^2$, hence so is
every component by \eqref{eq:kmeuler} and injectivity of $a$.
For $A=\mathbb C[p,\xi]/(t)$ only $s^{-1}A/A\simeq A/(s)$ in the
quotient is killed by $s$. Thus $\widehat h'=\kappa U/s$,
$\kappa:=7S_8$, with $U$ polynomial on $s=t=0$ and determined
on $a\ne0$ since $A/(s)$ is a domain.

On the part of this cone with $a\ne0$, $G:=(\gamma\cdot\xi)(\gamma\cdot p)$ satisfies
$G^T=-G$, $GG^T=0$. Put $R:=\theta^TG\theta/4$. Then
\eqref{eq:kmeuler} gives
\[
 (j+2)aU_{j+2}=4R\wedge U_j,\quad U_0=ca^2,\qquad
 U=ca^2\exp(2R/a).
\]
The isotropic rows of $G$ make all Clifford contractions vanish.
For $\xi\ne0$ and $a\ne0$, $X:=\gamma\cdot\xi$ satisfies $X^2=0$ and
$\{X,\gamma\cdot\eta\}=2I$ if $\xi\cdot\eta=1$.
Thus $\ker X=\mathrm{im}\,X$ and $G$ has rank eight since
$\gamma\cdot p$ is invertible. Hence $R^4\ne0$, $R^5=0$.
For this residue at index and weight eight, the supersymmetry
relations discussed around eq.~(3.21) of ref.~\cite{kmward} connect
both ends. Either the scalar or the eight-fermion term fixes $c$.

This is the spin dependence of the constant-velocity interaction
\cite{hks,np}. In eq.~(8) of ref.~\cite{np},
$\partial_j\mapsto\mathrm i\xi_j$ gives the same exponent.
A total derivative along free motion gives a factor of $t$, and
the Laplacian of $r^{-7}$ gives a contact term. We use the residue
just derived from the physical charges.

Represent the $\mathbf{44}$ by harmonic quadratics
$|ij\rangle=x_ix_j-\delta_{ij}x^2/9$ in an auxiliary vector $x$.
Then $R_{ij}$ acts by $x_i\partial_{x_j}-x_j\partial_{x_i}$. Thus $R$
generates $Nx=p(\xi\cdot x)-\xi(p\cdot x)$.
Since $N^2=-a\xi\xi^T$ and $N^3=0$, the exponential sends $P(x)$
to $P(e^{2N/a}x)$. Absorb $a^2$ into the argument and substitute
$k$ for $p$ on the cone. With harmonic projection $\mathcal P$
the resulting polynomial extension gives
\begin{equation}
 \widehat h'_{\mathbf{44},\mathbf{44}} P(x)
   =\frac{\kappa c}{s}\,\mathcal P P(m),\qquad
 m_i=k^2 x_i+2k_i(\xi\cdot x)-2\xi_i(k\cdot x)-2\xi_i(\xi\cdot x).
 \label{eq:ward44symbol}
\end{equation}
In particular when evaluating at $x^2=0$ the output projection
can be omitted.  The input tensor must still be traceless.

Modulo contacts this changes the block by $t\widehat T_{44}$,
the symbol of $[h_0,T_{44}]$. By averaging take $T_{44}$ equivariant,
of slow degree $-9$, supported on the $\mathbf{44}$ block.
Linearity of $t$ in $p$ gives order at most three. At momentum
degree $d$, Fourier degree $-d\ge-3$ ensures smooth homogeneous
coefficients off $y=0$ as in appendix~\ref{sec:wardconstraints}.
Add $[q^0_\alpha,T_{44}]$ to $\delta q_\alpha$ with the same sign
to preserve \eqref{eq:bodywardcomm} by Jacobi. This auxiliary choice
need not preserve Hermiticity and defines no physical isometry.

\subsection{The local two-form from the charge matrix element}
\label{sec:wardmatrix}
At $e_0$ use the unnormalized $Y=n_i n_j|ij\rangle$,
so $Y=|00\rangle$ and $\mathrm i L_{01}Y=2|01\rangle$.
Let $\mathcal D(A)$ subtract the $|00\rangle$ coordinate of
$\sum_\alpha A_{\alpha\alpha}$ from the $|01\rangle$ coordinate of
$\gamma^{01}_{\beta\alpha}A_{\beta\alpha}$, summing both indices.
To avoid a vanishing common factor at $u=0$ set
\[
 V_\alpha(u):=r^u V_\alpha,\qquad
 M(u):=\mathcal D\big(\delta q_\beta V_\alpha(u)\big).
\]
Only $M(0)$ returns to the physical frame. It is invariant because
$T_{44}$ kills the odd $V_\alpha$ and both contractions of
$q^0_\beta V_\alpha$ vanish before applying $T_{44}$.
The changed charge has order at most four, so $\deg M\le4$.

Define scalar functions $\mathsf H_1,\mathsf H_2$ by the $\mathbf{44}$ projections
\[
 h'(r^u Y)\big|_{\mathbf{44}}=r^{u-11}\mathsf H_1(u)Y,\qquad
 h'(r^u \mathrm iL_{ij}Y)\big|_{\mathbf{44}}=r^{u-11}\mathsf H_2(u)\mathrm iL_{ij}Y .
\]
These are the only possibilities by covariance.  At the pole the
$\mathbf{44}$ contains one scalar, one vector and no
$\mathbf{28}$ of $\mathrm{Spin}(8)$.

Since $q^0_\alpha(r^{u+2}Y)=(u+11)V_\alpha(u)/11$ and
$h_0(r^{u+2}Y)=-u(u+11)r^uY/2$, the free singlet identity gives
the trace and two-form of $q^0_\beta V_\alpha(u)$,
\[
 -88u\,r^uY,\qquad -44u\,r^u\mathrm iL_{ij}Y .
\]
These hold also at $u=-11$ by polynomiality. Thus $\mathcal D$
kills this product and also $q^0_\beta h'V_\alpha(u)$, since parity
and covariance force $h'V_\alpha(u)$ to be proportional to
$V_\alpha(u-11)$.

Apply $\mathcal D$ to \eqref{eq:bodywardcomm} with index $\beta$ acting on $V_\alpha(u)$.
The left side gives $88u(\mathsf H_2-\mathsf H_1)$. On the right
the extracted output and input have angular and radial degrees
$(2,u-9)$ and $(1,u+1)$, giving factors $u(11-u)/2$ and $-u(u+9)/2$
from $h_0$. Cancelling $u/2$ polynomially gives
\[
 (11-u)M(u)+(u+9)M(u-2)=176\big(\mathsf H_2(u)-\mathsf H_1(u)\big).
\]
On a monomial of degree $j$ the operator on the left preserves
degree with leading coefficient $20-2j$ for $0\le j\le4$.
In particular if $\mathsf H_2-\mathsf H_1=b_0+b_1u+b_2u^2$ then $M$ is quadratic
at most, and
\begin{equation}
 M(0)=\frac{44}{5}\big(b_0+b_1-b_2/4\big).
 \label{eq:ward44value}
\end{equation}
For example the images of $1,u,u^2$ are $20,18u-18$ and
$16u^2-32u+36$, which proves this last formula.

To extract this difference from \eqref{eq:ward44symbol}, set
$n=e_0$, $x=e_0+\mathrm i e_1$, $B_0 y=y_0 e_1-y_1 e_0$ and use
the traceless input
\[
 z=\left(\frac{B_0}{2\mathrm i}-\frac12 I\right)y,\quad
 w=u-2,\quad b=u+9,\qquad
 T_{ij}(y)=r^w\left(y_i z_j+z_i y_j+\frac{r^2}{9}\delta_{ij}\right).
\]
It represents $r^u((\mathrm i L_{01}Y)/(2\mathrm i)-Y)$.
Here $x^2=x\cdot z=0$, so $T_{xx}=0$ identically, while
$Y(n,x)=1$ and $(\mathrm iL_{01}Y)(n,x)=2\mathrm i$.
Thus the output at $(n,x)$ is $\mathsf H_2-\mathsf H_1$.

By Fourier convolution in $m_i m_j$, $k$ differentiates only
$T_{ij}$ and $\xi$ only $f:=r^{-7}$, with phase $(-\mathrm i)^4=1$.
Locality allows a smooth compact extension from a neighborhood of $n$.
Use subscripts for derivatives of $f$, with $\partial_x:=x\cdot\partial_y$.
At $y=n$,
\begin{align*}
 f_j&=-7n_j,\qquad f_{ij}=63n_i n_j-7\delta_{ij},\\
 f_{xij}&=-693n_i n_j+63(x_i n_j+n_i x_j+\delta_{ij}),\\
 f_{xxij}&=9009n_i n_j-1386(x_i n_j+n_i x_j)
                  -693\delta_{ij}+126x_i x_j .
\end{align*}

Contract with $x$ for further directional derivatives. Put
$D_j:=\partial_iT_{ij}$. Using $y\cdot z=-r^2/2$,
$\partial_x z=-x$ and $\operatorname{div}z=-9/2$ gives
\[
 D_j=b r^w(z_j-7y_j/18),\qquad
 \partial_jD_j=-\frac89 b(u+7)r^w,\qquad
 \Delta T_{ij}=wb\,r^{-2}T_{ij}.
\]
At the pole, keeping $n$ fixed in $T_{nx}:=n_i x_j T_{ij}$,
\begin{align*}
 T_{nn}&=-8/9,& T_{nx}&=-7/18,\\
 \partial_x T_{nn}&=-(8u+9)/9,&
 \partial_x T_{nx}&=-7u/18,&
 \partial_x^2 T_{nn}&=-2u(4u+1)/9 .
\end{align*}

The $k^4 x_i x_j$ term vanishes. Table~\ref{tab:contractions} lists
the remaining terms in order of increasing number of derivatives on $f$.
\begin{table}[t]
\centering
\begin{tabular}{ll}
\hline
Contraction at $n$ & Value\\
\hline
$f_x x_j\Delta D_j-f_j x_i\partial_x\Delta T_{ij}$
 & $49wb/2$\\
$-f_{xj} x_i\Delta T_{ij}$ & $49wb/2$\\
$f_{xx}\partial_jD_j$ & $-56b(u+7)$\\
$-2 f_{xj}\partial_x D_j$ & $959bw/9+175b$\\
$f_{ij}\partial_x^2 T_{ij}$ & $-14u(4u+1)$\\
$-2 f_{xxj}D_j$ & $-1134b$\\
$2 f_{xij}\partial_x T_{ij}$ & $1134u+1386$\\
$f_{xxij}T_{ij}$ & $-6930$\\
\hline
\end{tabular}
\caption{Contributions to $(\mathsf H_2-\mathsf H_1)/(4c)$ at the pole $n$.}
\label{tab:contractions}
\end{table}
For row one, use the divergence and $\partial_x T_{nx}$ formulas
at $u-2$ on $\Delta T$. For rows one and four respectively we use
\[
 \begin{aligned}
 x_j\Delta D_j&=-7wb(u+7)/18,& n_j x_i\partial_x\Delta T_{ij}&=-7wb(u-2)/18,\\
 n_j\partial_xD_j&=-8bw/9-25b/18,&x_j\partial_xD_j&=-7bw/18.
 \end{aligned}
\]

Summing and applying \eqref{eq:ward44value} gives
\[
 \mathsf H_2-\mathsf H_1=c\left(-82012+\frac{12740}{9}u
 +\frac{1568}{9}u^2\right),\qquad M(0)=-709632c .
\]

Covariance fixes the $\mathbf{44}$ by the vector coordinate.
The $\mathbf{84}$ restricts to $\mathbf{28}+\mathbf{56}_v$, so
its only candidate $n\wedge(e_i\wedge e_j)$ is excluded by even
orbital parity. Since $\mathrm iL_{01}Y(e_0)=2|01\rangle$, restoring
the common factor $\sqrt{9/(8S_8)}$ of \eqref{eq:Yangular} gives
\[
 \mathcal K_{ij}=\frac{M(0)}{2}\,\mathrm i L_{ij}Y
 =-354816\,c\,\mathrm i L_{ij}Y .
\]
This calculation uses no zero-energy inverse or projection.

\subsection{Weighted charge estimates and weak zero solutions}
\label{sec:wardest}
To exclude an $r^{-9}$ contribution from the corrected solution,
take a physical singlet $u\in D(H)$ with $W^5Hu\in L^2$.
This covers $u=V$ for existence and $u=V-aT$ for the flux.

For a fixed exterior cutoff $\eta$ equal to one far out, take
$g=\eta R^4(1+R/L)^{-4}$, $N_L=\|R^{-1}gu\|$.
The singlet bound~\eqref{eq:exteriorhardy} with $9<121/8$ and the product
identity, first with an auxiliary outer cutoff and then removing it at
fixed $L$, give
\[
 9N_L^2\le\mathfrak h[gu]=\Re\langle g^2u,Hu\rangle+
 \frac12\|u\nabla g\|^2\le N_L\|W^5 Hu\|+8N_L^2+C .
\]
Off the fixed collar
$|R\partial_R g|\le4g$, so $N_L$ and $\mathfrak h[gu]$ stay bounded.
The commutator $\|[Q_\beta,g]u\|^2=\|u\nabla g\|^2/2$ and Fatou's
lemma give $W^4Q_\beta u\in L^2$. Only $gu$ needed the singlet bound.

The common domain of appendix~\ref{app:charges} gives
$Q_\beta u\in D(H^{1/2})$. For $g_M=W^5\chi(R/M)$ with a smooth
compact radial cutoff equal to one near zero,
$|\nabla g_M|\le C W^4$ uniformly. For fixed $\alpha,\beta$,
\begin{align*}
 \|g_M Q_\alpha Q_\beta u\|
 &\le\|Q_\alpha(g_M Q_\beta u)\|+C\|W^4Q_\beta u\|\\
 &=\|Q_\beta(g_M Q_\beta u)\|+C\|W^4Q_\beta u\|\\
 &\le\|W^5 Hu\|+C'\|W^4Q_\beta u\|.
\end{align*}
Fatou's lemma as $M\to\infty$ gives \eqref{eq:wardweight} on the
full transverse space.

Let $1_L$ denote the indicator of a shell $R\asymp L$ containing the part of
the cone with $L<r<2L$. The bound just proved gives
\[
 \|1_L Q_\alpha Q_\beta u\|
 \le C L^{-5}\|1_L W^5Q_\alpha Q_\beta u\|=o(L^{-5}).
\]
This excludes the $L^{-9/2}$ norm of a nonzero $r^{-9}$ term
with the remainder in \eqref{eq:fourcolumns}.

Finally let $X$ be either $Z-d_0T/9$ or $Z$, and use the corresponding $V$ of the
main text. Gauge averaging and local elliptic regularity give
smoothness of $V$ since $HV$ is smooth. In either case
$H_{\rm diff}(X-V)$ is annihilated by every charge. Localizing by
invariant cutoffs, the physical commutation relations give
$H_{\rm diff}D_{ij}=0$ for $D_{ij}:=C_{ij}(X-V)$.
Equation~\eqref{eq:fourcolumns} gives $C_{ij}X\in L^2$.
For $V\in D(H)$ the common charge norm gives
$\|Q_\alpha Q_\beta V\|=\|HV\|$, so $D_{ij}\in L^2$.
With $\xi_M=\chi(R/M)$, integration by parts then yields
\[
 \|Q_\alpha(\xi_M D_{ij})\|^2
 =\frac12\|D_{ij}\nabla\xi_M\|^2\longrightarrow0 .
\]
Closedness puts $D_{ij}$ in the physical kernel. No operator domain
condition on the growing test $X$ is required.

\section{Bound-state projection and three-graviton comparison}
\label{app:dictionary}
We extract the external-leg coefficient in section~\ref{sec:coupling}
from the zero-energy projection and compare its magnitude with that
of the corresponding coefficient in the three-graviton amplitude,
in the same normalization.

In canonical units write $H:=h_2$, $\Omega:=\Omega_2$, $h_0:=-\Delta_y/2$
and $I:=\mathcal T J_c\chi_{\rm out}$ for the bounded vacuum insertion.
For fixed packets $f,g\in D(h_0)$ remove the free external propagators,
\[
 \lim_{w\uparrow0}w\langle(w-h_0)f,
 [I^\dagger(w-H)^{-1}I-(w-h_0)^{-1}](w-h_0)g\rangle
 =V(f)\overline{V(g)} ,
\]
where $V(f):=-\langle h_0 f,I^\dagger\Omega\rangle$. Indeed $w/(w-E)$
is bounded by one for $w<0$, $E\ge0$ and tends to zero except at
$E=0$. Thus $w(w-H)^{-1}$ converges strongly to the projection onto
$\Omega$, while $h_0$ has no normalizable zero-energy state.

Take the polarization of section~\ref{sec:coupling}, $p\in\mathbb C^9$
with $p^Tp=\rho^2$, $\rho\ge0$ real, and a smooth $\kappa$ equal to
one up to 1 and zero beyond 2. Only the total singlet contributes
to $V$. With $N_Y:=\sqrt{9/(8S_8)}$ the projection on the full cover is
\[
 \begin{aligned}
 f_L&:=\kappa(r/L)\cos(\bar p\cdot y)\varepsilon_i\varepsilon_j|ij\rangle ,
 \\
 (f_L)_{\rm singlet}
 &=-\frac{N_Y S_8}{99}(\bar p\cdot\varepsilon)^2r^2a(r)Y,\qquad
 a(r):=\kappa(r/L)F(\rho r).
 \end{aligned}
\]
The fourth spherical moment gives $1/(9\cdot11)$ after the two equal
contractions cancel the Taylor factor $1/2$. For complex $p$,
the higher spherical moments pair the remaining factors of $\bar p$
into powers of $\bar p^T\bar p=\rho^2$. The free equation before
cutoff gives $F''+12F'/s+F=0$, $F(0)=1$. Its regular solution is the
average of $e^{\mathrm i su}$ on $[-1,1]$ with weight $(1-u^2)^5$,
as integration by parts verifies.

Equation~\eqref{eq:fulltail} gives $I^\dagger\Omega=B_{\rm can}r^{-9}Y+\eta$
with $r^{11/2}\eta\in L^2$ outside a fixed ball. Since
$-2h_0(r^2aY)=(r^2a''+12ra')Y$, the tail contributes through
\[
 \int_0^\infty(ra''+12a')\,\mathrm dr=[ra'+11a]_0^\infty=-11.
\]

Extending the tail integral through the ball costs $O(\rho^2)$
in the radial coefficient. Outside, $r^2a''+12ra'$ equals $-(\rho r)^2a$ plus
a bounded term on $[L,2L]$ since $F,sF'$ are bounded. Their squared
norms with measure $r^{-3}\mathrm dr$ are bounded respectively by
\[
 C\rho^2\int_0^\infty s|F(s)|^2\,\mathrm ds
 \qquad\text{and}\qquad CL^{-2}.
\]
Two integrations by parts give $F(s)=O(s^{-2})$ at infinity.
Pairing with $\eta$ therefore gives the joint estimate
\begin{equation}
 V(f_L)=\bigl[g_0+O(\rho+L^{-1})\bigr]\,(p\cdot\varepsilon^*)^2,\qquad
 g_0=\frac{N_Y S_8}{18}B_{\rm can}.
 \label{eq:channelsleg}
\end{equation}
The joint limit $\rho\downarrow0$, $L\uparrow\infty$ concerns the coefficient after extracting the polynomial.
At fixed null $p$ we remove the cutoff only after the $w$ limit,
obtaining eq.~\eqref{eq:zeroleg}. Cutting
$I^\dagger\Omega$ before applying $-h_0$ and testing against the uncut
null wave would give zero at each $L$.

At fixed null $p$ include transverse excitations using the physical
column $\mathcal W_{\le8}$ before the auxiliary $\mathbf{44}$ change
(appendix~\ref{sec:sevenjetbridge}). Define $\mathcal J$ by acting with
the slow derivatives, undoing the dilation by
$u(y,z)\mapsto r^4u(y,\sqrt r\,w)$, applying the inner and cone cutoffs
and restoring $\mathcal T$. At finite $L$, $\mathcal J f_L$ is a smooth
compact physical test in $D(H)$, hence
\[
 \langle(H\mathcal J-\mathcal J h_0)f_L,\Omega\rangle
 =-\langle\mathcal J h_0 f_L,\Omega\rangle .
\]
By equivariance project first onto the singlet, where $h_0f_L$
has order-$d$ derivatives $O_p(L^{-d})$ supported on the shell.
The leading column agrees with $I$ up to rapid Gaussian errors
(appendix~\ref{app:fastgap}). At index $b>0$ the coefficient of $d$
derivatives has fast norm $O(r^{-3b/2+d})$, $2d\le b$, by appendix~\ref{sec:kmpair}.
Thus $(\mathcal J-I)h_0 f_L$ in this sector has fast norm $O_p(L^{-3/2})$
and full norm $O_p(L^3)$. The shell norm of $\Omega$ is $O(L^{-9/2})$
by eq.~\eqref{eq:fulltail}, so the change is $O_p(L^{-3/2})$.

In ref.~\cite{michelscheinpflugyin}, eq.~(23), $|1/(\sqrt{2\pi}r)|^2$
cancels the orbit factor $4\pi r^2/2$, leaving the full sphere.
Thus $|B|=N_Y|B_{\rm can}|$ in their eq.~(24).
For Herderschee and Maldacena (HM) \cite{herderscheemaldacena}
take length $L_{\rm HM}:=(2\pi)^{1/3}\ell_p$ and time $L_{\rm HM}^2/R_-$
with Planck length $\ell_p$ and null radius $R_-$. The separation is
$\sqrt2 L_{\rm HM}r$. Set $R_-=L_{\rm HM}=1$. For ranks $(1,1,2)$,
integer fluxes $(n_1,n_2,n_1+n_2)$ and spatial radius $R_9$ take
\[
 p=(p_1-p_2)/\sqrt2=t\varepsilon,\qquad
 \varepsilon=(\boldsymbol e_9+\mathrm i\boldsymbol e_8)/\sqrt2,\qquad
 t:=\delta n/R_9,\qquad\delta n:=n_1-n_2 .
\]
With the canonical normalization of HM, eqs.~(14)--(15), the
three-graviton coefficient in eq.~(20) is reproduced by the
compactified matrix model in eq.~(61). We use the equation numbers
of the arXiv v4 PDF of HM. The corresponding equations in the HTML
version are (23)--(24), (30) and (75).

Converting each of the three external states to continuum
normalization gives a factor $\sqrt{2\pi R_9}$ per state.
Converting the flux conservation condition and stripping off
the momentum-conserving delta function gives $1/(2\pi R_9)$,
leaving $\sqrt{2\pi R_9}$ in all. For real momenta, the change to $P:=p_1+p_2$
and $p$ has absolute Jacobian $\sqrt2$ per component,
\[
 \mathrm d^9p_1\,\mathrm d^9p_2
 =2^{-9/2}\,\mathrm d^9P\,\mathrm d^9p .
\]
The square root gives $2^{-9/4}$ in the state normalization.
At real momenta the normalized even pair sums the two waves
at $\pm p$ with weight $1/\sqrt2$ each. The cosine uses $1/2$, giving
another $2^{-1/2}$. Dividing by $(p\cdot\varepsilon^*)^2=t^2\ne0$
as in eqs.~(C.1)--(C.4) of ref.~\cite{michelscheinpflugyin} gives
\[
 g_3=\frac{(2\pi)^{3/2}2\sqrt2(\delta n)^2}{R_9^{5/2}t^2}\sqrt{2\pi R_9}\,
 2^{-9/4}2^{-1/2}=2^{3/4}\pi^2=|g_0|.
\]

At fixed flux, decompactification gives a soft limit. To approach $t_*>0$ take $n_1=m+1$,
$n_2=-m$ with $2m+1$ nearest to $t_*R_9$ among odd integers.
Then $|t-t_*|\le R_9^{-1}$ and the outgoing flux is coprime to rank two.
Matching HM eqs.~(41), (46)--(48) still requires control of both boundary
states, the relative continuum and the bound-state projection as the gap
closes. After decompactification at fixed momenta, an $o(t^2)$ error
in the normalized leg would suffice for the leading soft coefficient.
Factorization as in ref.~\cite{michelscheinpflugyin}, eqs.~(27)--(30),
remains open here.

\end{document}